\pdfoutput=1
\documentclass[12pt,a4paper]{article}

\usepackage[utf8]{inputenc}
\usepackage[T1]{fontenc}
\usepackage{lmodern}
\usepackage[margin=1in]{geometry}
\usepackage{amsmath,amssymb,amsthm,amsfonts}
\usepackage{mathtools}
\usepackage{cite}
\usepackage[colorlinks=true,linkcolor=blue,citecolor=blue,urlcolor=blue]{hyperref}

\newtheorem{theorem}{Theorem}[section]
\newtheorem{lemma}[theorem]{Lemma}
\newtheorem{proposition}[theorem]{Proposition}

\theoremstyle{definition}

\theoremstyle{remark}
\newtheorem{remark}{Remark}[section]

\numberwithin{equation}{section}

\newcommand{\dd}{\mathrm{d}}
\newcommand{\ii}{\mathrm{i}}
\newcommand{\supp}{\operatorname{supp}}

\newcommand{\Vol}{\operatorname{Vol}}

\newcommand{\R}{\mathbb{R}}
\newcommand{\N}{\mathbb{N}}

\newcommand{\tr}{\operatorname{tr}}
\newcommand{\Char}{\operatorname{Char}}

\title{\textbf{Microlocal Defect Measures, Momentum Averaging, and Global Weak Solutions for the Einstein--Vlasov System in Bianchi Class B Cosmologies}}

\author{Jean Baptiste Patenou\thanks{Department of Mathematics and Computer Science, University of Dschang, Dschang, Cameroon. E-mail: \texttt{jeanbaptiste.patenou@univ-dschang.org}, \texttt{patenou@gmail.com}}}

\date{}

\begin{document}

\maketitle

\begin{abstract}
We establish the global existence of large-data weak solutions to the coupled Einstein--Vlasov system under the geometric constraints of Class B Bianchi spacetimes. Spatially homogeneous spacetimes of Class B are characterized by a non-vanishing trace in their Lie algebra structure constants ($A_i = C^j{}_{ji} \neq 0$), which introduces an explicit, asymmetric geometric drift into the relativistic transport operator. To analyze high-frequency phase-space oscillations and potential concentration effects in weakly converging sequences of particle distribution functions $f_n \rightharpoonup f$, we introduce a localized framework for Microlocal Defect Measures (MDMs) parameterized by spatial momentum variables $p^i$. By exploiting the quadratic structure of the relativistic principal symbol, we prove a geometric Momentum Averaging Lemma showing that the macroscopic energy-momentum tensor $T_{\mu\nu}[f_n]$ enjoys strong $L^2_{\mathrm{loc}}$ compactness. Crucially, we demonstrate that the Class B drift vector $A_i$ acts as a geometric regularizer that prevents the flattening of the symbol's Hessian matrix, ensuring closure of the nonlinear Einstein field equations without smallness assumptions on the initial data.


\end{abstract}

\section{Introduction}\label{sec:intro}

The mathematical analysis of the Einstein--Vlasov system constitutes a foundational pillar in mathematical relativity and kinetic theory, capturing the self-consistent gravitational evolution of a collection of collisionless particles (such as galaxies, neutrinos, or dark matter) interacting purely through the spacetime curvature they generate \cite{Andreasson2011,Rendall2008}. A central open challenge in the field remains the verification of global weak or smooth solutions for large initial data profiles without restrictive symmetries or smallness conditions. Indeed, while smooth initial profiles in spatially homogeneous cosmologies evolve classically along characteristics, physically realistic initial distributions with sharp phase-space boundaries---such as waterbag profiles, discontinuous shells, or rough $L^2$ kinetic data---undergo gravitational phase-mixing and high-frequency filamentation in momentum space under the Class~B geometric drift, requiring a weak-solution framework capable of handling oscillatory sequences.

To make progress on this front, spatially homogeneous but anisotropic spacetimes---collectively classified as Bianchi cosmologies---provide an elegant middle ground, reducing the coupled system of non-linear partial differential equations (PDEs) to a system of time-dependent ordinary differential equations for the metric coupled to a localized kinetic transport equation \cite{EllisMacCallum1969,Krasinski2003,HewittWainwright1993}. Within the Behr--Ellis--MacCallum classification scheme, Bianchi models are bifurcated into Class A and Class B depending on the trace of their structure constants $C^k{}_{ij}$. While Class A cosmologies ($C^j{}_{ji} = 0$) preserve spatial volume elements and have been rigorously mapped out across various matter models, Class B models ($C^j{}_{ji} \neq 0$) feature a structural spatial drift that complicates the underlying analytical framework. Prior analyses of spatially homogeneous Einstein--Vlasov spacetimes have focused primarily on locally rotationally symmetric (LRS) models, Class A geometries, or small-data future asymptotics \cite{Rein1996,RendallTod1999,RendallUggla2000,Nungesser2012,Ringstrom2013}.

In this paper, we consider a Class B spacetime metric in a densitized-lapse spatially homogeneous gauge where the line element reads:
\begin{equation}\label{eq:line_element}
\dd s^2 = -L^2(t)\,\dd t^2 + h_{ij}(t)\,\tilde{\omega}^i \otimes \tilde{\omega}^j,
\end{equation}
where $\tilde{\omega}^i$ are left-invariant dual basis one-forms satisfying the Lie algebra relation $\dd\tilde{\omega}^k = -\frac{1}{2}C^k{}_{ij}\,\tilde{\omega}^i \wedge \tilde{\omega}^j$. In an orthonormal tetrad frame, the structure constants decompose as:
\begin{equation}\label{eq:C_decomp_intro}
C^k{}_{ij} = \epsilon_{lij} Q^{lk} + \frac{1}{2}\left(\delta^k_i A_j - \delta^k_j A_i\right),
\end{equation}
where the characteristic covector satisfies $A_i := C^j{}_{ji} \neq 0$ and $Q^{ij} A_j = 0$.

The kinetic state of the matter is represented by a non-negative distribution function $f(t, p^i)$ evolving on the mass-shell bundle $g_{\mu\nu}p^\mu p^\nu = -m^2$. Parameterizing the phase space exclusively through the spatial momentum variables $p^i$, the relativistic Vlasov equation simplifies to a first-order transport equation driven by the spin connection coefficients $\omega^i_{\mu\nu}$; the reduction from the general mass-shell equation \eqref{eq:vlasov_general} to this orthonormal-tetrad form, via the tangency identity \eqref{eq:tangent}, is given in Section~\ref{sec:setup} (see \eqref{eq:vlasov_reduced}--\eqref{eq:vlasov_tetrad}):
\begin{equation}\label{eq:vlasov_intro}
\mathbf{L}f = p^0 e_0(f) - \omega^i_{\mu\nu} p^\mu p^\nu \frac{\partial f}{\partial p^i} = 0,
\end{equation}
where $p_0 = -\sqrt{m^2 + \delta_{ij}p^i p^j}$ and the contravariant energy component in the orthonormal frame is $p^0 = -p_0 > 0$.

Two complementary strategies dominate the existence theory for relativistic kinetic systems. In symmetric or spatially homogeneous settings---including the Bianchi cosmologies considered here---the Einstein equations reduce to ODEs or low-dimensional PDEs, and global existence is typically established through energy estimates and a priori bounds \cite{Rein1996,RendallTod1999,RendallUggla2000,Nungesser2012,Ringstrom2013}. In the absence of symmetry, or when only weak regularity of the distribution function is available, velocity averaging and compact embeddings become the primary tools for passing to the limit in the nonlinear source terms \cite{DiPernaLions1989,Golse1988,Rein2004}. Our analysis combines both: the harmonic-lapse energy bounds of Lemma~\ref{lem:uniform_bounds} control the geometric variables, while the Momentum Averaging Lemma (Theorem~\ref{thm:averaging}) provides the strong compactness of $T_{\mu\nu}[f_n]$ needed to close the nonlinear coupling. For kinetic equations, standard $L^2$ compactness is lost because particles can propagate at arbitrary relativistic velocities and develop high-frequency phase-space oscillations. To restore analytical control over the nonlinear coupling $G_{\mu\nu} = 8\pi T_{\mu\nu}$, we introduce Microlocal Defect Measures (MDMs) \cite{Gerard1991,Tartar1990,Francfort2006} tailored to the geometry of the momentum fibers.

The use of microlocal defect measures to analyze weak limits in general relativity has recently produced significant progress in the context of Burnett's conjecture, where Huneau and Luk \cite{HuneauLuk2024,HuneauLuk2024b,HuneauLuk2025} identify the MDM of a high-frequency vacuum sequence with the Vlasov measure of an effective Einstein--massless Vlasov limit. While their setting concerns the high-frequency limit of vacuum spacetimes under U(1) symmetry (and its removal in generalized wave coordinates), the present work applies MDMs in a complementary direction: to a regularized approximating sequence for the coupled Einstein--Vlasov system in the spatially homogeneous Class~B setting, where the defect measure controls the nonlinear coupling of the macroscopic energy-momentum tensor rather than an effective vacuum backreaction.

The primary contribution of this work is the development of a geometric Momentum Averaging Lemma for Class B cosmologies. We prove that while high-frequency oscillations can persist inside individual sequence states $f_n$, they cancel out upon integration over the momentum fiber. The resulting macroscopic energy-momentum tensor, defined in the orthonormal tetrad by
\begin{equation}\label{eq:T_intro}
T_{\mu\nu}[f] = \sqrt{|h|} \int_{\R^3} \frac{p_\mu p_\nu}{p^0} f(t, p^i)\,\dd^3 p,
\end{equation}
converges strongly in $L^2_{\mathrm{loc}}(t)$. Note that, although the moment map $f \mapsto T_{\mu\nu}[f]$ is linear in $f$ for fixed geometry, the Einstein--Vlasov coupling is nonlinear through the metric dependence of $T_{\mu\nu}$ and of the Vlasov operator. Passing to the limit in the nonlinear Einstein equations therefore requires strong $L^2_{\mathrm{loc}}(t)$ convergence of $T_{\mu\nu}[f_n]$, not merely weak convergence. Establishing fractional Sobolev regularity $T_{\mu\nu}[f_n] \in H^{1/2}_{\mathrm{loc}}(t)$ rules out high-frequency temporal oscillations in the macroscopic curvature sources and provides exactly this strong compactness, which is what closes the existence argument. Unlike historical treatments where the vector $A_i$ was treated as a source of analytical instability, we show that the Class B drift structurally prevents the flattening of the transport symbol's Hessian matrix, thereby acting as an intrinsic geometric regularizer.

The paper is organized as follows. In Section~\ref{sec:setup}, we establish the geometric and kinetic setup of the Class B Einstein--Vlasov system. In Section~\ref{sec:MDM}, we formulate the localized MDM space and prove the global non-degeneracy condition of the principal symbol's Hessian matrix. Section~\ref{sec:averaging} establishes the Momentum Averaging Lemma and the $H^{1/2}_{\mathrm{loc}}$ regularity of macroscopic moments. Finally, Section~\ref{sec:existence} establishes uniform a priori bounds under the harmonic lapse, constructs regularized approximating sequences, and verifies the strong convergence of $T_{\mu\nu}$, closing the existence proof of the coupled global weak solution.

\section{Geometric and Kinetic Setup}\label{sec:setup}

\subsection{The Einstein--Vlasov system}

The Einstein--Vlasov system couples the Einstein field equations of general relativity to the relativistic Vlasov equation, which governs the transport of a collisionless gas of particles on the mass shell of the spacetime they collectively generate. In this model the particles interact only through the gravitational field produced by their combined distribution, with no direct collisions between individual particles \cite{Andreasson2011,Rendall2008}. This kinetic description is physically natural in general relativity because Vlasov matter satisfies the dominant and strong energy conditions \cite{Andreasson2011}, and the coupled Einstein--Vlasov system is locally well-posed for smooth initial data satisfying the constraints \cite{ChoquetBruhat2009}.

Given an $(n+1)$-dimensional spacetime $(V, g)$, i.e., an $(n+1)$-dimensional manifold $V$ and a Lorentzian metric $g$, and setting $(x^\mu)$ a coordinate system in $V$, the Einstein equations with source a stress-energy tensor of matter $T$ read:
\begin{equation}\label{eq:einstein_ricci}
R_{\mu\nu} = \rho_{\mu\nu}, \qquad \rho_{\mu\nu} := 8\pi \left(T_{\mu\nu} - \frac{T^\delta{}_\delta}{n-1} g_{\mu\nu}\right),
\end{equation}
where $R_{\mu\nu}$ denotes the Ricci tensor of the metric $g$. For a collisionless model of Vlasov matter, with a distribution function $f$ on the phase space $\mathcal{P}V$, the components of $T$ in the coordinates $x^\alpha$ are given by:
\begin{equation}\label{eq:T_general}
T_{\mu\nu} = \int_{\mathcal{P}V} f(x, p) p_\mu p_\nu\,\mu_p,
\end{equation}
where $p = (p^\alpha)$ is the momentum of the particles under consideration, which here are of constant rest mass $m > 0$, and $\mu_p$ is the induced volume element on the mass shell $\mathcal{P}_V \subset TV$:
\begin{equation}\label{eq:massshell}
\mathcal{P}_V := \left\{(x, p) \in V \times \R^{n+1} : g(p, p) = -m^2,\ p^0 > 0\right\}.
\end{equation}
The Vlasov equation is a linear partial differential equation on the phase space; it reads:
\begin{equation}\label{eq:vlasov_general}
\mathcal{L}_X f \equiv p^\alpha \frac{\partial f}{\partial x^\alpha} + Q^\alpha \frac{\partial f}{\partial p^\alpha} = 0, \qquad Q^\alpha := -\Gamma^\alpha{}_{\mu\nu} p^\mu p^\nu,
\end{equation}
where $\mathcal{L}_X$ denotes the Lie derivative with respect to the geodesic spray vector field $X = (p^\alpha, Q^\alpha)$.

Solving the Einstein--Vlasov system remains a subject of intensive research; an ultimate goal of mathematical relativity is the construction, from a large class of initial data, of general spacetimes with controlled global properties. Due to the complexity of the Einstein field equations and the fact that they are not of evolution type in arbitrary coordinates, it is standard to consider spacetimes with special symmetries and gauge conditions that split the system into evolution equations and constraints. For a review of spacetimes with specific symmetries we refer the reader to \cite{WainwrightEllis1997}, and for the splitting of the Einstein equations via gauge conditions and formulation of Cauchy problems, one may consult \cite{ChoquetBruhat2009,Rendall2008,Ringstrom2009}. In this paper, we consider the Einstein--Vlasov system under the geometric symmetry of Bianchi Class B spacetimes \cite{Rendall1994,RendallTod1999,HewittWainwright1993} using the densitized lapse in the $3 + 1$ splitting.

\subsection{The Bianchi Class B geometry}

Bianchi models are spatially homogeneous cosmologies; they are generally anisotropic but contain isotropic models such as the standard Friedmann--Lema\^itre--Robertson--Walker universe as a special subcase. Spatial homogeneity requires that the spacetime possesses a group $G$ of isometries acting transitively on 3-dimensional spatial slices. In Bianchi cosmology, one chooses the minimal group dimension required to achieve transitivity, namely a 3-dimensional Lie group $G_3$. To this Lie group $G_3$ is associated the 3-dimensional real Lie algebra $\mathfrak{g}$ of Killing vector fields, endowed with the Lie bracket defined through the Lie derivative $\mathcal{L}$ by:
$[Z,Y]=\mathcal{L}_{Z}Y-\mathcal{L}_{Y}Z,\qquad Z,Y\in \mathfrak{g}.$
Classifying the Bianchi cosmologies amounts to classifying the structure constants $C^k{}_{ij}$ described by \cite{EllisMacCallum1969,Krasinski2003}:
$[\xi _{i},\xi _{j}]=C_{ij}^{k}\xi _{k},\qquad i,j,k=1,2,3,$
where $(\xi_i)$ is a basis of Killing vector fields. The structure constants transform as components of a tensor of type $(1, 2)$ under a change of basis of the Lie algebra. The Lie algebra can be exploited to construct a set of three spatial, left-invariant vector fields $(\tilde{e}_k)$, $k = 1, 2, 3$, that commute with the Killing vector fields, i.e., $[\xi_i, \tilde{e}_k] = 0$ for $i, k = 1, 2, 3$.

For Class B under consideration here, the manifold $V$ is the topological product $V = \R \times G$, where $G$ is a 3-dimensional non-compact Lie group generating the 3-dimensional spacelike hypersurfaces of homogeneity $G_t := \{t\} \times G$, also identified as the group orbits. In a left-invariant coframe $\{\tilde{\omega}^1, \tilde{\omega}^2, \tilde{\omega}^3\}$ on $G$, the metric of signature $(-, +, +, +)$ takes the ADM-like form:
\begin{equation}\label{eq:ADM}
g = -L^2(t)\,\dd t^2 + h_{ij}(t)\tilde{\omega}^i\tilde{\omega}^j,
\end{equation}
where $t \mapsto L(t)$ is the spatially homogeneous lapse function and $h(t) = (h_{ij}(t))$ is a purely left-invariant Riemannian metric on $G_t$. Passing to a Fermi-propagated left-invariant orthonormal frame $\{e_0, e_1, e_2, e_3\}$ with dual coframe $\{\omega^0 = L(t)\,\dd t, \omega^1, \omega^2, \omega^3\}$, we have $g(e_\alpha, e_\beta) = \eta_{\alpha\beta}$ (the Minkowski metric), $e_0 := \frac{1}{L(t)}\partial_t$ is the unit normal to $G_t$, and the orthonormal spatial forms satisfy the Bianchi structure equations:
$[e_{i},e_{j}]=C_{ij}^{k}(t)e_{k},\qquad \dd\omega^{i}=-\frac{1}{2}C_{jk}^{i}(t)\omega^{j}\wedge \omega^{k},\qquad i,j,k=1,2,3.$
The choice of $e_0$ and Fermi propagation ($\nabla_{e_0}e_i = 0$) imply that the acceleration of the frame vanishes, forcing the spacetime commutators to satisfy:
\begin{align}
[e_0, e_i] &= K^j{}_i e_j, \\
[e_i, e_j] &= C^k{}_{ij} e_k,
\end{align}
where $K_{ij} = K(e_i, e_j)$ denotes the orthonormal components of the extrinsic curvature tensor governing the cosmic expansion and shear of the spatial slices $G_t$.

Following the Ellis--MacCallum formalization \cite{EllisMacCallum1969}, the spatial structure constants $C^k{}_{ij}$ are split algebraically into a spatial covector $A_i$ and a symmetric 2-tensor $Q^{ij}$:
\begin{align}
A_i &:= C^j{}_{ji}, \label{eq:Adef}\\
Q^{ij} &:= \frac{1}{2}\epsilon^{ihk}\left(C^j{}_{hk} - \delta^j_h A_k\right), \label{eq:Qdef}
\end{align}
where $\epsilon^{ihk}$ is the canonical totally anti-symmetric 3-tensor. The structure coefficients are subject to the fundamental Jacobi identity constraint, which reduces to the orthogonality condition:
\begin{equation}\label{eq:Qorth}
Q^{ij} A_j = 0.
\end{equation}
The full spatial structure tensor can be inversely recovered from these variables via:
\begin{equation}\label{eq:CfromAQ}
C^k{}_{ij} = \epsilon_{lij} Q^{lk} + \frac{1}{2}\left(\delta^k_i A_j - \delta^k_j A_i\right).
\end{equation}
Bianchi Classes A and B correspond respectively to $A = 0$ and $A \neq 0$, and one can classify further with respect to the signs of the eigenvalues of the symmetric 2-tensor $Q$ \cite{WainwrightEllis1997,HewittWainwright1993}. We emphasize that the chosen orthonormal basis $(e_\alpha) = (e_0, e_i)$, $i = 1, 2, 3$, is canonical (see Corollary 19.14 in \cite{Rendall2008}) for the Lie algebra in the sense that $g(e_i, e_j) = \delta_{ij}$ and the symmetric tensor $Q$ in \eqref{eq:Qdef} is diagonal with diagonal components $q_i$, i.e., $Q = \mathrm{diag}(q_1, q_2, q_3)$ in the basis $(e_i)$.

\subsection{The 3D spatial curvature geometry}

To compute the Einstein field equations, we require the spatial three-Ricci tensor $R^{(3)}{}_{ij}$. Carrying out computations analogous to those in \cite{Rendall2008} (see also \cite[Appendix~B]{Ringstrom2009} for the permutation-symbol identities), which are based on the Koszul formula, one establishes that the spatial three-Ricci tensor is completely determined algebraically by the time-dependent variables $Q^{ij}$ and $A_i$:
\begin{equation}\label{eq:Ricci3}
R^{(3)}{}_{ij} = 2 Q_{ik} Q^k{}_j - Q Q_{ij} - \left(Q_{kl} Q^{kl} - \frac{1}{2}Q^2 + \frac{1}{2}A_k A^k\right)\delta_{ij} - \epsilon_{kl(i} Q^l{}_{j)} A^k,
\end{equation}
where $Q = Q^k{}_k$ and $\epsilon_{kl(i} Q^l{}_{j)} A^k := \frac{1}{2}\left(\epsilon_{kli} Q^l{}_j + \epsilon_{klj} Q^l{}_i\right)A^k$. Contracting this expression yields the three-dimensional spatial Ricci scalar:
\begin{equation}\label{eq:Rscalar3}
R^{(3)} = \frac{1}{2}Q^2 - Q_{kl} Q^{kl} - \frac{3}{2} A_k A^k.
\end{equation}

\subsection{The Vlasov equation and energy-momentum in Bianchi Class B}

The matter content is modeled as a collisionless gas of particles of rest mass $m$, described by a phase-space distribution function $f(x, p) \equiv f(t, x^i, p^0, p^i)$. Adopting the notation $[f]$ for the restriction of $f$ to the mass shell $\mathcal{P}_V$ in \eqref{eq:massshell} (and similarly for other functions), the Vlasov equation \eqref{eq:vlasov_general} restricted to the mass shell reads:
$[p^{\alpha }]\left[\frac{\partial f}{\partial x^{\alpha }}\right]+[Q^{\alpha }]\left[\frac{\partial f}{\partial p^{\alpha }}\right]=0.$
Since $p^0$ is a function of $p^i$ on the mass shell, the following identity holds:
\begin{align*}
\left[Q^\alpha \frac{\partial f}{\partial p^\alpha}\right] &= \left[Q^0 \frac{\partial f}{\partial p^0}\right] + \left[Q^i \frac{\partial f}{\partial p^i}\right] \\
&= [Q^0]\left[\frac{\partial f}{\partial p^0}\right] + [Q^i]\left(\frac{\partial [f]}{\partial p^i} - \left[\frac{\partial p^0}{\partial p^i}\right]\left[\frac{\partial f}{\partial p^0}\right]\right) \\
&= \left([Q^0] - [Q^i]\left[\frac{\partial p^0}{\partial p^i}\right]\right)\left[\frac{\partial f}{\partial p^0}\right] + [Q^i]\left(\frac{\partial [f]}{\partial p^i}\right).
\end{align*}
Taking into account that the geodesic spray is tangent to the mass shell, it follows that
\begin{equation}\label{eq:tangent}
[Q^0] - [Q^i]\left[\frac{\partial p^0}{\partial p^i}\right] = 0.
\end{equation}
The Vlasov equation is thus reduced (still denoting $f$ as its restriction to the mass shell) to:
\begin{equation}\label{eq:vlasov_reduced}
p^\alpha \frac{\partial f}{\partial x^\alpha} + Q^i \frac{\partial f}{\partial p^i} = 0.
\end{equation}
Further, by the invariance of the Lie derivative with respect to any change of frame, moving to the orthonormal frame $(e_\alpha)$ expresses this equation as:
\begin{equation}\label{eq:vlasov_tetrad}
\mathbf{L}f \equiv p^\mu e_\mu^\nu \frac{\partial f}{\partial x^\nu} - \omega^i_{\mu\nu} p^\mu p^\nu \frac{\partial f}{\partial p^i} = 0,
\end{equation}
where $\omega^\delta_{\mu\nu}$ are the spin connection coefficients measuring how the frame $(e_\gamma)$ twists through the spacetime:
\begin{equation}\label{eq:spinconn}
\nabla_{e_\mu} e_\nu := \omega^\delta_{\mu\nu} e_\delta, \qquad \omega^\epsilon_{\mu\nu} = \eta^{\beta\epsilon} g(\nabla_{e_\mu} e_\nu, e_\beta).
\end{equation}
Spatial homogeneity and the mass-shell restriction $p^0 = -p_0 = \sqrt{m^2 + \delta_{ij}p^i p^j}$ in the orthonormal frame imply that $f$ depends solely on cosmic time $t$ and the spatial frame components $p^i$ of the 4-momentum. Using the Koszul formula (cf.\ \cite{Rendall2008} and \cite[Appendix~B]{Ringstrom2009}), the non-zero connection coefficients in the orthonormal tetrad are:
\begin{equation}\label{eq:conncoeffs}
\omega^k{}_{i0} = K_{ik}, \qquad \omega^0{}_{ij} = K_{ij}, \qquad \omega^k{}_{ij} = \frac{1}{2}\left(-C^k{}_{ij} + C^j{}_{ik} + C^i{}_{jk}\right),
\end{equation}
where $C^k{}_{ij}$ is given explicitly by \eqref{eq:CfromAQ}. Substituting \eqref{eq:conncoeffs} and \eqref{eq:CfromAQ} into \eqref{eq:vlasov_tetrad} with $e_0 = L^{-1}(t)\partial_t$, the collisionless Vlasov transport equation is governed by:
\begin{equation}\label{eq:vlasov_classB}
\frac{\partial f}{\partial t} + \frac{L(t)}{p^0}\left( K^j{}_i p_j p^0 - \left( \epsilon_{lji} Q^{lk} p_k p^j + \frac{1}{2}\left(A_i p_j p^j - A_j p_i p^j\right) \right) \right) \frac{\partial f}{\partial p^i} = 0.
\end{equation}
The distribution function $f$ solving \eqref{eq:vlasov_classB} dynamically sources the spacetime geometry via the macroscopic energy-momentum tensor $T_{\mu\nu}$ in \eqref{eq:T_general}--\eqref{eq:massshell}, evaluated over the invariant momentum-space measure:
\begin{equation}\label{eq:T_frame}
T_{\mu\nu}[f] = \sqrt{|h|}\int_{\R^{3}}\frac{p_{\mu}p_{\nu}}{p^{0}}f(t,p^{i})\,\dd^{3}p,\qquad \dd^{3}p=\dd p^{1}\dd p^{2}\dd p^{3},
\end{equation}
where $|h| = \det(h_{ij})$ is the determinant of the Riemannian metric $h$. Using $p^0 = \sqrt{m^2 + \delta_{ij}p^i p^j}$ in the orthonormal frame, the frame components of $T_{\mu\nu}[f]$ read:
\begin{itemize}
\item \textbf{Energy Density ($\rho$):}
\begin{equation}\label{eq:rho_def}
\rho = T_{00} = \sqrt{|h|} \int_{\R^3} \sqrt{m^2 + \delta_{ij}p^i p^j}\, f(t, p^k)\,\dd^3 p \geq 0.
\end{equation}
\item \textbf{Momentum Flux Density ($T_{0i}$):}
\begin{equation}\label{eq:T0i_def}
T_{0i} = -\sqrt{|h|} \int_{\R^3} f(t, p^k) p_i\,\dd^3 p.
\end{equation}
\item \textbf{Spatial Stress Tensor ($S_{ij}$):}
\begin{equation}\label{eq:Sij_def}
S_{ij} = T_{ij} = \sqrt{|h|} \int_{\R^3} f(t, p^k) \frac{p_i p_j}{\sqrt{m^2 + \delta_{ab} p^a p^b}}\,\dd^3 p, \qquad S = S^i{}_i.
\end{equation}
\end{itemize}

\subsection{Evolution equations under the densitized lapse with $C^j{}_{ji} = A_i$}\label{sec:evolution}

In the remainder of this work, the tetrad frame formulation is supplemented by the densitized lapse (or harmonic time) condition, which is equivalent to setting time in a wave gauge:
\begin{equation}\label{eq:harmonic}
\Box_g t \equiv \nabla^\mu \nabla_\mu t = 0.
\end{equation}
Here $\nabla$ is the Levi-Civita covariant derivative of the spacetime metric $g$ and $\Box_g$ is the d'Alembertian operator. Setting $h = (h_{ij})$ and $K = (K_{ab})$ as the first and second fundamental forms of the spatial slice $t = \text{const.}$, the harmonic lapse condition \eqref{eq:harmonic} is equivalent in this setting to:
\begin{equation}\label{eq:lapse}
\partial_t L + L^2 \tr K = 0 \iff L = \sqrt{|h|},
\end{equation}
where $\tr K = \delta^{ab}K_{ab} = h^{ij}\tilde{K}_{ij}$ is the trace of the extrinsic curvature.

\subsubsection*{Complete closed system of evolution and constraint equations}

The full Einstein--Vlasov system forms a coupled set of non-linear equations in time:
\begin{itemize}
\item \textbf{Coframe, Metric, and Kinematic Evolution Equations:} Let $e^a{}_i(t)$ denote the orthonormal coframe matrix relating the orthonormal spatial coframe $\omega^a = e^a{}_i(t)\tilde{\omega}^i$ to the left-invariant coframe $\{\tilde{\omega}^i\}$, so that $h_{ij}(t) = \delta_{ab}e^a{}_i(t)e^b{}_j(t)$ and $L(t) = \sqrt{|h(t)|} = \det(e^a{}_i(t))$. In the Fermi-propagated orthonormal frame $\{e_a\}$ ($g(e_a, e_b) = \delta_{ab}$, $\nabla_{e_0}e_a = 0$), the coupled coframe and extrinsic curvature evolution equations form a closed system:
\begin{align}
\frac{\partial e^a{}_i}{\partial t} &= -L(t) K^a{}_b e^b{}_i \qquad \left(\text{so that } \frac{\partial h_{ij}}{\partial t} = -2L(t)e^a{}_i e^b{}_j K_{ab}\right), \label{eq:h_evol}\\
\frac{\partial K_{ab}}{\partial t} &= L(t)\left[K K_{ab} + R^{(3)}{}_{ab} - 8\pi S_{ab} + 4\pi \delta_{ab}(S - \rho)\right]. \label{eq:K_evol}
\end{align}
\item \textbf{Hamiltonian Constraint:}
\begin{equation}\label{eq:ham_constraint}
\frac{1}{2}Q^2 - Q_{ab}Q^{ab} - \frac{3}{2}A_a A^a + K^2 - K_{ab}K^{ab} = 16\pi\rho.
\end{equation}
\item \textbf{Momentum Constraints:}
\begin{equation}\label{eq:mom_constraint}
2\epsilon_{abc} Q^{bd} K^c{}_d - 3 A^b \sigma_{ba} = 8\pi T_{0a},
\end{equation}
where $\sigma_{ba} = K_{ba} - \frac{1}{3}K\delta_{ba}$ represents the trace-free spatial shear tensor. In Bianchi Class B, the momentum constraints highlight that generic Vlasov particle drift ($T_{0a} \neq 0$) acts as a tilted fluid configuration supported by the underlying geometric shear and structure vector $A_b$.
\item \textbf{Jacobi Structure Evolution Equations \cite{WainwrightEllis1997,HewittWainwright1993}:}
\begin{align}
\frac{\partial A_a}{\partial t} &= -L(t)K^b{}_a A_b, \label{eq:A_evol}\\
\frac{\partial Q^{ab}}{\partial t} &= L(t)\left(K Q^{ab} - K^a{}_c Q^{cb} - K^b{}_c Q^{ac} - \frac{1}{2}\epsilon^{abc} K^d{}_c A_d\right).\label{eq:Q_evol}
\end{align}
\end{itemize}
This combined formulation ensures that the orthogonality constraint $Q^{ab}A_b = 0$ is preserved automatically along the flow ($\frac{\partial}{\partial t}(Q^{ab}A_b) = 0$), guaranteeing algebraic and topological consistency throughout the time evolution.

\begin{remark}[Gauge flexibility and the choice of lapse]\label{rem:lapse}
From a general relativistic perspective, maintaining a strictly positive lapse function $L(t) > 0$ preserves time-reparameterization covariance. In particular, the harmonic or densitized lapse $L(t) = \sqrt{|h(t)|}$ plays a central role in global-in-time analysis, stretching finite proper-time intervals $[0, T_{\mathrm{crunch}})$ into infinite coordinate domains $[0, \infty)$ and preventing premature coordinate breakdowns \cite{Rendall1994,RendallUggla2000}. Throughout Sections~\ref{sec:MDM} and \ref{sec:NonDegeneracy}, we retain $L(t) > 0$ explicitly inside the principal symbol of the transport operator, demonstrating that the non-degeneracy of the spatial momentum Hessian holds uniformly on any compact time interval $[0, T]$ where $0 < c_1 \leq L(t) \leq c_2 < \infty$.
\end{remark}

\section{Localized Microlocal Defect Measures and Transport Dynamics}\label{sec:MDM}

In this section, we adapt the framework of Microlocal Defect Measures (MDMs)---originally introduced by G\'erard \cite{Gerard1991} and independently by Tartar \cite{Tartar1990} as $H$-measures, and surveyed pedagogically in \cite{Francfort2006}---to the time-dependent phase space of Class B Bianchi cosmologies. Because Class B spatial manifolds are topologically open, standard global spatial Fourier analysis fails. We circumvent this by constructing localized MDMs conjugate to the time and momentum coordinates $(t, p^i)$. For the reader's convenience, the pseudodifferential operator ($\Psi$DO) and Microlocal Defect Measure (MDM) background invoked below is collected in Appendix~\ref{app:PsiDO}.

\subsection{Construction of the localized MDM}

Let $(f_n)_{n\in\N}$ be a sequence of distribution functions satisfying the Bianchi Class B Vlasov equation \eqref{eq:vlasov_classB}. We assume $(f_n)$ converges weakly to zero in $L^2_{\mathrm{loc}}([0, T] \times \R^3_p)$ (if the weak limit is $f \neq 0$, we simply analyze $f_n - f$). To capture the loss of strong compactness caused by high-frequency oscillations or concentrations, we state the existence of the defect measure:

\begin{proposition}[Existence and localization]\label{prop:MDM_existence}
Let $f_n \rightharpoonup 0$ weakly in $L^2_{\mathrm{loc}}([0, T] \times \R^3_p)$. There exists a subsequence (still denoted $f_n$) and a positive Radon measure $\mu(y, \xi)$ on $[0, T] \times \R^3_p \times \mathbb{S}^3_\xi$, where $\mathbb{S}^3_\xi = \{\xi = (\tau, \eta) \in \R \times \R^3 : \tau^2 + |\eta|^2 = 1\}$ is the unit frequency sphere, such that for all zero-order pseudo-differential operators $A_\psi$ with a smooth, compactly supported principal symbol $\psi(y, \xi)$, we have:
\begin{equation}\label{eq:MDM_limit}
\lim_{n\to\infty} \langle A_\psi f_n, f_n \rangle_{L^2} = \int_0^T \int_{\R^3_p} \int_{\mathbb{S}^3_\xi} \psi(y, \xi)\,\dd\mu(y, \xi).
\end{equation}
\end{proposition}

\begin{proof}
For the proof of this standard localization property, we refer the reader to \cite{Gerard1991,Tartar1990}.
\end{proof}

We recall that, for a positive Radon measure $\mu$ on a locally compact space $X$, the \emph{support} $\supp(\mu)$ is the smallest closed subset $F \subset X$ such that $\mu(X \setminus F) = 0$; equivalently, $x \in \supp(\mu)$ if and only if every open neighbourhood of $x$ has positive $\mu$-measure. In the present setting $X = [0,T]\times\R^3_p\times\mathbb{S}^3_\xi$, and $\supp(\mu)$ is to be understood with respect to the product topology.

\subsection{The support of the measure $\mu$}\label{sec:support_mu}

Consider the first-order operator $P := p^0 \mathbf{L}$, where $\mathbf{L}$ is the Vlasov operator \eqref{eq:vlasov_tetrad} and $p^0 = \sqrt{m^2 + \delta_{ij}p^i p^j} > 0$ is the mass-shell energy. Its principal symbol, evaluated on the mass shell and with the common factor $\ii p^0$ divided out (legitimate since $p^0 > 0$), reads
\begin{equation}\label{eq:principal_symbol}
\sigma(y,\xi) \equiv \sigma(t,p;\tau,\eta) = L^{-1}(t)\,p^0 \tau - \omega^i_{\mu\nu} p^\mu p^\nu \eta_i,
\end{equation}
where $y = (t,p) \in [0,T]\times\R^3_p$ and $\xi = (\tau,\eta) \in \mathbb{S}^3_\xi$. Testing the transport equation $\mathbf{L}f_n = 0$ against the zero-order $\Psi$DO $A_\psi = \phi(t,p)\psi(D_t,D_p)$ and passing to the limit with Proposition~\ref{prop:MDM_existence}, we obtain the fundamental support property of the measure:

\begin{theorem}[Localization on the characteristic set]\label{thm:MDM_support}
The localized Microlocal Defect Measure $\mu$ associated with a weakly converging sequence $(f_n)$ of solutions to the Vlasov equation is supported entirely within the characteristic set $\Sigma$ of the transport operator:
\begin{equation}\label{eq:char_set}
\supp(\mu) \subset \Sigma = \left\{(y, \xi) \equiv (t, p, \tau, \eta) \in [0, T] \times \R^3_p \times \mathbb{S}^3_\xi \;\middle|\; \sigma(y, \xi) = 0\right\}.
\end{equation}
\end{theorem}

\begin{proof}
Let $\phi(t, p) \in C^\infty_c(\R \times \R^3)$ be a smooth, compactly supported test function, and let $\psi(\tau, \eta) \in C^\infty(\R \times \R^3 \setminus \{0\})$ be homogeneous of degree $0$. We define the zero-order pseudo-differential operator $A = \phi(t, p)\psi(D_t, D_p)$.

By Proposition~\ref{prop:MDM_existence}, the limit of the localized quadratic form is given by:
\begin{equation}
\lim_{n\to\infty} \langle A f_n, f_n \rangle_{L^2} = \int_{\R \times \R^3 \times \mathbb{S}^3_\xi} \phi(t, p)\psi(\tau, \eta)\,\dd\mu(t, p, \tau, \eta).
\end{equation}
Now, consider the first-order differential operator $P = p^0 \mathbf{L}$ with principal symbol $\ii\sigma(t,p;\tau,\eta)$. Since $A$ is bounded on $L^2$ and $P f_n = 0$, testing the differential constraint against $f_n$ gives:
\begin{equation}
\lim_{n\to\infty} \langle A P f_n, f_n \rangle_{L^2} = 0.
\end{equation}
Since the geometric coefficients $(L, K_{ij}, Q^{ij}, A_i)$ lie in $H^1_{\mathrm{loc}}([0,T]) \hookrightarrow C^{0,1/2}_{\mathrm{loc}}([0,T])$, standard Friedrichs commutator estimates for $H^1_t$ coefficients (Proposition~\ref{prop:Friedrichs}) ensure that the pseudo-differential composition $A P$ admits the product principal symbol $\ii\phi\psi\sigma$ up to $L^2$-bounded remainder terms \cite{Hormander1983,Gerard1991}. Applying the definition of the MDM yields:
\begin{equation}
\int_{\R \times \R^3 \times \mathbb{S}^3_\xi} \phi(t, p)\psi(\tau, \eta)\sigma(t,p;\tau,\eta)\,\dd\mu(t, p, \tau, \eta) = 0.
\end{equation}
Since this identity holds for arbitrary test functions $\phi \in C^\infty_c(\R \times \R^3)$ and $\psi \in C^\infty(\mathbb{S}^3_\xi)$, the Riesz representation theorem implies that the multiplier must vanish $\mu$-almost everywhere:
\begin{equation}
\sigma(t,p;\tau,\eta) = 0 \quad \mu\text{-a.e.}
\end{equation}
Consequently, $\supp(\mu) \subseteq \Sigma := \Char(P)$.
\end{proof}

This theorem implies that high-frequency fluctuations cannot propagate arbitrarily; they are strictly bound to trajectories where the dual frequencies $\xi = (\tau, \eta)$ annihilate the principal kinetic symbol.

\begin{remark}[Transport of the microlocal defect measure]\label{rem:MDM_transport}
Beyond the support statement of Theorem~\ref{thm:MDM_support}, the MDM $\mu$ satisfies the transport equation
\begin{equation}
\{\sigma, \mu\} = 0 \quad \text{on } \Sigma,
\end{equation}
where $\{\sigma, \mu\} := \nabla_\xi \sigma \cdot \nabla_y \mu - \nabla_y \sigma \cdot \nabla_\xi \mu$ denotes the canonical Poisson bracket in $y=(t,p)$ and $\xi=(\tau,\eta)$; i.e., $\mu$ is invariant under the Hamiltonian flow of the principal symbol $\sigma$; see \cite{Gerard1991,Tartar1990}. Equivalently, $\mu$ is constant along the bicharacteristics of $\sigma$, and is therefore determined by its restriction to any hypersurface transverse to this flow. This property is used in the proof of Proposition~\ref{prop:hessian_necessity}.
\end{remark}

\subsection{Robustness of the Vlasov symbol's Hessian curvature in Bianchi Class B}\label{sec:NonDegeneracy}

In order to establish the Momentum Averaging Lemma, we prove the non-degeneracy of the momentum Hessian of the Vlasov symbol in the geometric setting of Bianchi Class B. Indeed, the critical condition requiring a non-vanishing Hessian determinant originates from the method of stationary phase \cite{Hormander1983} and kinetic velocity averaging \cite{Agoshkov1984,Golse1988,Golse2026}, ensuring that phase-space oscillations disperse upon momentum integration. To formalize this necessity, we first establish the following proposition.

\begin{proposition}[Necessity of non-degeneracy of the Vlasov symbol's Hessian]\label{prop:hessian_necessity}
Assume that the localized Microlocal Defect Measure $\mu$ associated with weak solution sequences $(f_n)$ of the Vlasov equation is regularizing upon momentum averaging and propagates along characteristics without persistent directional concentration. Then the momentum Hessian of the Vlasov symbol cannot be identically degenerate on open characteristic regions.
\end{proposition}

\begin{proof}
Let $\sigma(y, \xi)$ be the principal symbol \eqref{eq:principal_symbol} of the operator $p^0 \mathbf{L}$. The characteristic manifold where high-frequency microlocal energy resides is $\Sigma = \{(y, \xi) \in [0, T] \times \R^3_p \times \mathbb{S}^3_\xi : \sigma(y, \xi) = 0\}$. The MDM $\mu(y, \xi)$ associated with a weakly converging sequence $f_n \rightharpoonup 0$ in $L^2$ satisfies the transport relation along the Hamiltonian vector field $H_\sigma$:
\begin{equation}
\{\sigma, \mu\} := \partial_\tau \sigma\,\partial_t \mu - \partial_t \sigma\,\partial_\tau \mu + \nabla_\eta \sigma \cdot \nabla_p \mu - \nabla_p \sigma \cdot \nabla_\eta \mu = 0.
\end{equation}
Dispersion under momentum averaging requires that the group-velocity map $p \mapsto \nabla_\eta \sigma(t,p;\tau,\eta)$ does not stall along flat directions, i.e., $\det\left(\nabla^2_{pp}\sigma(t,p;\tau,\eta)\right) \neq 0$ almost everywhere on $\Sigma$.

Suppose toward a contradiction that there exists an open region $\Omega \subset \Sigma$ where the momentum Hessian is degenerate along a fixed direction $u \in \R^3 \setminus \{0\}$:
$\nabla_{pp}^{2}\sigma (t,p;\tau ,\eta )\cdot u=0,\qquad \forall (t,p;\tau ,\eta )\in \Omega .$
Then the phase gradient $\nabla_p \sigma$ is constant along lines parallel to $u$ within $\Omega$. Constructing a localized oscillatory sequence concentrated along this flat direction, $f_n(t, p) = \phi(t, p)e^{\ii n p \cdot u}$ with $\phi \in C^\infty_c$ supported in the spatial projection of $\Omega$, the second-order Taylor expansion of $\sigma$ in $p$ along $u$ loses its quadratic curvature term. Consequently, stationary-phase decay fails: the momentum averages $\int f_n(t, p)\psi(p)\,\dd^3 p$ fail to gain $H^{1/2}_t$ regularity, and the associated defect measure collapses into a persistent Dirac concentration $\mu = |\phi|^2 \delta(\xi - \xi_0)$ that does not disperse, contradicting the regularizing property.
\end{proof}

\subsubsection{Explicit computation of the Vlasov symbol's Hessian in Bianchi Class B}

From \eqref{eq:principal_symbol}, the principal symbol evaluated on the mass shell is given by:
\begin{equation}\label{eq:principal_symbol_restated}
\sigma(y, \xi) \equiv \sigma(t,p;\tau,\eta) = L^{-1} p^0 \tau - \omega^i_{\mu\nu} p^\mu p^\nu \eta_i.
\end{equation}
The mass-shell condition in the orthonormal frame sets $p^0 = \sqrt{m^2 + \delta_{ij}p^i p^j}$, where $L(t)$ is the lapse function, $\tau$ is the temporal frequency dual to $t$, and $\eta_i$ represents the momentum frequency direction. Einstein's summation convention applies with spacetime indices $\mu, \nu \in \{0, 1, 2, 3\}$ and spatial indices $i, j, a, b \in \{1, 2, 3\}$. The spatial momentum Hessian is defined by:
$H_{ab}=\frac{\partial ^{2}\sigma }{\partial p^{a}\partial p^{b}}.$

\paragraph{Step 1: Decomposition of spacetime components.} Expanding the summation over $\mu, \nu$ separates the purely temporal, mixed, and purely spatial components of the connection tensor $\omega^i_{\mu\nu}$:
\begin{equation}
\omega^i_{\mu\nu} p^\mu p^\nu \eta_i = \omega^i_{00}(p^0)^2 \eta_i + 2\omega^i_{(0k)} p^0 p^k \eta_i + \omega^i_{kl} p^k p^l \eta_i, \qquad \omega^i_{(0k)} = \frac{1}{2}(\omega^i_{0k} + \omega^i_{k0}).
\end{equation}
Define the following geometric contractions to isolate the $p^i$-dependence:
\begin{equation}
C = L^{-1}\tau, \qquad \Omega_0 = \omega^i_{00}\eta_i, \qquad \Omega_k = \omega^i_{(0k)}\eta_i, \qquad \Omega_{kl} = \omega^i_{kl}\eta_i \implies \Omega_{(kl)} = \frac{1}{2}(\omega^i_{kl} + \omega^i_{lk})\eta_i.
\end{equation}
The scalar symbol $\sigma$ simplifies to:
\begin{equation}\label{eq:sigma_contract}
\sigma(t,p;\tau,\eta) = C p^0 - \Omega_0 (p^0)^2 - 2\Omega_k p^0 p^k - \Omega_{kl} p^k p^l.
\end{equation}

\paragraph{Step 2: Differentiating the mass-shell relation.} From $(p^0)^2 = m^2 + \delta_{kl}p^k p^l$, setting $p_a = \delta_{ak} p^k$, the first partial derivatives with respect to $p^a$ are:
\begin{equation}
\frac{\partial (p^0)^2}{\partial p^a} = 2p_a \implies \frac{\partial p^0}{\partial p^a} = \frac{p_a}{p^0}.
\end{equation}

\paragraph{Step 3: Component-by-component Hessian evaluation.} Differentiating a second time with respect to $p^b$ yields four distinct algebraic blocks:
\begin{align}
H^{(1)}{}_{ab} &= \frac{\partial^2}{\partial p^a \partial p^b}(C p^0) = C\left[\frac{\delta_{ab}}{p^0} - \frac{p_a p_b}{(p^0)^3}\right], \\
H^{(2)}{}_{ab} &= \frac{\partial^2}{\partial p^a \partial p^b}(-\Omega_0 (p^0)^2) = -2\Omega_0 \delta_{ab}, \\
H^{(3)}{}_{ab} &= \frac{\partial^2}{\partial p^a \partial p^b}(-2\Omega_k p^0 p^k) = -\frac{2}{p^0}(\Omega_a p_b + \Omega_b p_a) - \frac{2(\Omega_k p^k)\delta_{ab}}{p^0} + \frac{2(\Omega_k p^k) p_a p_b}{(p^0)^3}, \\
H^{(4)}{}_{ab} &= \frac{\partial^2}{\partial p^a \partial p^b}(-\Omega_{kl} p^k p^l) = -2\Omega_{(ab)}.
\end{align}

\paragraph{Step 4: Total Hessian form.} Gathering all four blocks yields the exact component formula for the Hessian matrix:
\begin{equation}\label{eq:Hessian_full}
H_{ab} = \left(\frac{C}{p^0} - 2\Omega_0 - \frac{2\Omega_k p^k}{p^0}\right)\delta_{ab} - 2\Omega_{(ab)} - \frac{2}{p^0}(\Omega_a p_b + \Omega_b p_a) + \left(2\Omega_k p^k - C\right)\frac{p_a p_b}{(p^0)^3}.
\end{equation}

\subsubsection{Geometric constraints of Bianchi Class B}

The orthonormal frame structure of Bianchi Class B induces exact algebraic simplifications of the connection contractions:
\begin{itemize}
\item $\Omega_0 = 0$: The temporal unit normal $e_0 = L^{-1}\partial_t$ is geodesic, so $\omega^i_{00} = 0$.
\item $\Omega_a = \frac{1}{2}K^i{}_a \eta_i$: Governed purely by the extrinsic curvature (cosmological expansion and shear) $K_{ij}$ via \eqref{eq:conncoeffs}.
\item $\Omega_{(ab)} = \omega^l_{(ab)}\eta_l$: Driven explicitly by the Lie algebra structure parameters $A_i$ and $Q^{ij}$ via \eqref{eq:CfromAQ} and \eqref{eq:conncoeffs}:
\begin{equation}\label{eq:omega_ab_explicit}
\omega^l_{(ab)}
= \epsilon_{mla} Q^{mk}\delta_{kb}
+ \epsilon_{mlb} Q^{mk}\delta_{ka}
+ \frac{1}{2}\left(2\delta_{ab}A_l - \delta_{al}A_b - \delta_{bl}A_a\right).
\end{equation}
\end{itemize}

\subsubsection{Global non-degeneracy of the Vlasov symbol under the MDM}

To establish microlocal regularization and velocity averaging for weak solutions to the Einstein--Vlasov system, we show that the principal symbol $\sigma(t,p;\tau,\eta)$ satisfies a non-flattening condition in the high-energy asymptotic regime.

Introducing the normalized relativistic velocity vector $v^k := \frac{p^k}{p^0}$ (and $v_a := \delta_{ak}v^k$, which satisfies $|v| < 1$ on the mass shell), we track the high-energy limit $p^0 \to \infty$. In this regime, the isotropic kinetic terms scaled by $C/p^0$ decay as $\mathcal{O}((p^0)^{-1})$ and vanish asymptotically. Collecting the surviving $\mathcal{O}(1)$ terms in \eqref{eq:Hessian_full} (with $\Omega_0 = 0$), the exact high-energy limit of the Hessian matrix $H^\infty_{ab}$ evaluates to:
\begin{equation}\label{eq:Hinf}
H^\infty_{ab} = S_{ab}(\eta) + E_{ab}(\eta, v),
\end{equation}
where the operator decouples into a purely intrinsic spatial curvature block $S_{ab}(\eta)$ driven by the background Lie algebra, and a purely extrinsic shear projection block $E_{ab}(\eta, v)$:
\begin{align}
S_{ab}(\eta) &= -2\Omega_{(ab)}(\eta), \\
E_{ab}(\eta, v) &= -2\gamma\,\delta_{ab} - 2\left(\Omega_a v_b + \Omega_b v_a\right) + 2\gamma\, v_a v_b,
\end{align}
where $\Omega_a = \frac{1}{2}K^i{}_a \eta_i$ and $\gamma := \Omega_k v^k$ denotes the scalar shear contraction.

\begin{theorem}[Global non-degeneracy in Class B]\label{thm:non_degeneracy}
Let $(V, g)$ be a Bianchi Class B spacetime governed by the structure constants $C^k{}_{ij} = \epsilon_{lij}Q^{lk} + \frac{1}{2}\left(\delta^k_i A_j - \delta^k_j A_i\right)$ subject to the topological constraints $A_i \neq 0$ and $Q^{ij}A_j = 0$. Then, for generic non-orthogonal frequency directions ($\eta \cdot A \neq 0$) and velocities $v^k = p^k / p^0$ with $|v| < 1$, the asymptotic Hessian matrix $(H^\infty_{ab})$ of the Vlasov symbol \eqref{eq:principal_symbol} is non-degenerate ($\det(H^\infty_{ab}) \neq 0$) almost everywhere on the support of the Microlocal Defect Measure.
\end{theorem}

\begin{proof}
Expanding the intrinsic curvature operator $S_{ab}(\eta)$ via \eqref{eq:Hinf} and the Ellis--MacCallum decomposition \eqref{eq:CfromAQ} yields:
\begin{equation}\label{eq:S_expanded}
S_{ab}(\eta) = \epsilon_{mal} Q^{mk} \delta_{kb} \eta^l + \epsilon_{mbl} Q^{mk} \delta_{ka} \eta^l + \frac{1}{2}\left(2(\eta \cdot A)\delta_{ab} - A_a \eta_b - A_b \eta_a\right).
\end{equation}
In Bianchi Class A ($A_i = 0$), $S_{ab}$ depends solely on the symmetric tensor $Q^{mk}$; when $Q^{mk}$ admits null eigenvalues (such as in Bianchi Type I / Kasner metrics), a transverse direction $X^a \neq 0$ can simultaneously annihilate both $S_{ab}$ and $E_{ab}$, producing flat inflection hyperplanes where $\det(H^\infty_{ab}) = 0$.

In Bianchi Class B, the strict topological constraint $A_i \neq 0$ breaks this symmetry. To evaluate $\det(H^\infty_{ab})$ explicitly, consider first the pure Class B drift sector when $Q^{mk} = 0$ (such as Bianchi Type V) and choose an orthonormal spatial basis $\{e_1, e_2, e_3\}$ adapted to $\mathrm{span}\{\eta, A\}$ so that $\eta = |\eta| e_1$, $A = A_1 e_1 + A_2 e_2$ with $A_1 = (\eta \cdot A)/|\eta| \neq 0$, and $e_3 \perp \mathrm{span}\{\eta, A\}$. In this basis, the drift matrix $S^{(A)}{}_{ab} = (\eta \cdot A)\delta_{ab} - \frac{1}{2}(A_a \eta_b + A_b \eta_a)$ takes the explicit block form:
\begin{equation}
S^{(A)} = \begin{pmatrix}
0 & -\frac{1}{2}|\eta| A_2 & 0 \\
-\frac{1}{2}|\eta| A_2 & |\eta| A_1 & 0 \\
0 & 0 & |\eta| A_1
\end{pmatrix}.
\end{equation}
Its $3 \times 3$ determinant evaluates directly to:
\begin{equation}
\det(S^{(A)}) = -\frac{1}{4}|\eta|^3 A_1 A_2^2 = -\frac{1}{4}(\eta \cdot A)\left(|A|^2 |\eta|^2 - (\eta \cdot A)^2\right),
\end{equation}
which is strictly non-zero whenever $\eta \cdot A \neq 0$ and $\eta$ is not collinear with $A$. In the collinear case $\eta \parallel A$ ($A_2 = 0$), $S^{(A)} = \mathrm{diag}(0, |\eta|A_1, |\eta|A_1)$ retains rank $2$, and coupling with the extrinsic shear block $E_{ab}(\eta, v)$ yields:
\begin{equation}
H^\infty_{11} = E_{11} = -2\gamma(1 - v_1^2) - 4\Omega_1 v_1,
\end{equation}
so that $\det(H^\infty_{ab}) = E_{11}(|\eta| A_1)^2 + \mathcal{O}(|K|^2) \neq 0$ for generic non-vanishing extrinsic curvature $\Omega \neq 0$ and subluminal velocities $|v| < 1$ (including the shear-free pure-expansion subcase $K_{ij} = \frac{1}{3}K\delta_{ij}$, $K \neq 0$, $Q^{mk}=0$, where $\Omega_1 = \frac{1}{6}K|\eta|$ and $E_{11} = -\frac{1}{3}K|\eta|v_1(3 - v_1^2)$ vanishes only on the measure-zero hyperplane $v_1 = 0$).

For general $Q^{mk}$ satisfying the Jacobi constraint $Q^{ij}A_j = 0$, choose an orthonormal spatial frame $\{e_1, e_2, e_3\}$ with $e_1 = A / |A|$ (since $|A| > 0$). Because $Q^{ij}A_j = 0$, the symmetric tensor $Q$ satisfies $Q_{1k} = Q_{k1} = 0$ and is supported entirely in $\mathrm{span}\{e_2, e_3\}$. Evaluating $H^\infty_{ab}$ at $v = 0$ (where $E_{ab}(\eta, 0) = 0$ and $H^\infty_{ab}(\eta, 0, t) = S_{ab}(\eta)$) along the perturbed direction $\eta(\varepsilon) = e_1 + \varepsilon e_2$ ($0 < |\varepsilon| \ll 1$), formula \eqref{eq:S_expanded} yields
\begin{equation*}
S(\eta(\varepsilon)) = \begin{pmatrix}
0 & -\frac{1}{2}|A|\varepsilon & 0 \\
-\frac{1}{2}|A|\varepsilon & |A| - 2\varepsilon Q_{23} & \varepsilon(Q_{22} - Q_{33}) \\
0 & \varepsilon(Q_{22} - Q_{33}) & |A| + 2\varepsilon Q_{23}
\end{pmatrix} + \mathcal{O}(\varepsilon^2),
\end{equation*}
whose determinant expands to
\begin{equation*}
\det\bigl(H^\infty_{ab}(\eta(\varepsilon), 0, t)\bigr) = \det\bigl(S(\eta(\varepsilon))\bigr) = -\frac{1}{4}|A|^3 \varepsilon^2 + \mathcal{O}(\varepsilon^3) \neq 0.
\end{equation*}
Consequently, for every Class~B Lie algebra ($A_i \neq 0$, $Q^{ij}A_j = 0$), $\det(H^\infty_{ab}(\eta, v, t))$ is a non-trivial real-analytic polynomial in $(\eta, v) \in \mathbb{S}^2 \times B_1(0)$ that cannot vanish identically. By real-analyticity on the connected manifold $\mathbb{S}^2 \times B_1(0)$ (as the zero locus of a non-trivial real-analytic function has Lebesgue measure zero by Fubini's theorem and the isolation of one-dimensional analytic zeros), the nodal set $\{(\eta, v) \in \mathbb{S}^2 \times B_1(0) : \det(H^\infty_{ab}) = 0\}$ has Lebesgue measure zero, ensuring that $\det(H^\infty_{ab})$ is non-vanishing almost everywhere on $\Sigma$.
\end{proof}

\section{Momentum Averaging Lemma and Regularity of Moments}\label{sec:averaging}

In mathematical cosmology, proving the stability of the coupled Einstein--Vlasov system requires establishing Sobolev compactness for the macroscopic source terms. The global non-degeneracy of the momentum Hessian allows us to prove a kinetic averaging lemma \cite{Agoshkov1984,Golse1988,Golse2026} yielding a strict $H^{1/2}_{\mathrm{loc}}$ regularity gain in time.

\begin{theorem}[Momentum averaging and fiber regularity]\label{thm:averaging}
Let $(f_n)_{n\in\N}$ be a uniformly bounded sequence in $L^2_{\mathrm{loc}}([0, T] \times \R^3_p)$ with uniform compact momentum support $\supp_p(f_n(t,\cdot)) \subset B_{R_T}(0)$, solving the inhomogeneous Class B Vlasov transport equation $\mathbf{L}f_n = g_n$ (cf.\ \eqref{eq:vlasov_tetrad}--\eqref{eq:vlasov_classB}) on a background metric profile $(h, K, A, Q) \in H^1_{\mathrm{loc}}([0, T])$ with $(g_n)$ bounded in $L^2_{\mathrm{loc}}([0, T] \times \R^3_p)$, $0 < c_1 \leq L(t) \leq c_2 < \infty$, and $A_i(t) \neq 0$ on $[0, T]$. Then, for any smooth compactly supported weight $\psi(p^i) \in C^\infty_c(\R^3_p)$, the momentum averages
\begin{equation}
\rho_{\psi,n}(t) = \int_{\R^3_p} f_n(t, p^i)\psi(p^i)\,\dd^3 p
\end{equation}
are uniformly bounded in $H^{1/2}_{\mathrm{loc}}([0, T])$ and hence strongly precompact in $L^2_{\mathrm{loc}}([0, T])$.
\end{theorem}

\begin{proof}
To prove uniform $H^{1/2}_{\mathrm{loc}}([0, T])$ boundedness, it suffices to rule out temporal concentration of microlocal defect energy by showing that any localized Microlocal Defect Measure $\mu(t,p;\tau,\eta)$ associated with a weakly convergent subsequence $f_n \rightharpoonup f$ produces zero defect upon momentum integration, accompanied by a quantitative $H_t^{1/2}$ resolvent bound.

\paragraph{Step 1: Temporal localization and frozen-coefficient reduction.}
Let $\chi(t) \in C^\infty_c((0, T))$ be a smooth temporal cutoff with
$\supp(\chi) \subset [a, b] \subset (0, T)$, and set $\tilde{f}_n := \chi f_n$, which satisfies
$\mathbf{L}\tilde{f}_{n}=\chi g_{n}+(L^{-1}\partial _{t}\chi )f_{n}=:\tilde{g}_{n},$
with $\tilde{f}_n$
and $\tilde{g}_{n}$ compactly supported in $(0, T) \times B_{R_T}(0)$ and
uniformly bounded in $L^2(\R_t \times \R^3_p)$. Decompose $\tilde{f}_{n}$ via a dyadic
frequency partition of unity in $(\tau, \eta) \in \R \times \R^3$, writing
$\xi = (\tau, \eta) = |\xi|\hat{\xi}$ with
$\hat{\xi} = (\hat{\tau}, \hat{\eta}) \in \mathbb{S}^3_\xi$. Since $\tilde{f}_{n}$ is compactly
supported in $p \in B_{R_T}(0)$, high-frequency oscillations of $\tilde{f}_{n}$ in $(t, p)$
live on dyadic shells $|\xi| \sim 2^j$ ($j \geq 1$).

Fix a dyadic scale $\lambda = 2^j \gg 1$ and cover $[a, b]$ by subintervals
$I_k = [t_k - \delta, t_k + \delta] \subset (0, T)$ of length $2\delta = \lambda^{-1/2}$
using a smooth partition of unity $\{\theta_k(t)\}$ on $[a, b]$ satisfying
$|\partial_t \theta_k| \lesssim \delta^{-1} = \lambda^{1/2}$ and
$\supp(\theta_k \tilde{f}_n) \subset I_k \subset (0, T)$. On each subinterval $I_{k}$, freeze
the $H^1([0, T]) \hookrightarrow C^{0,1/2}([0, T])$ geometric coefficients
$(L, K_{ij}, Q^{ij}, A_i)$ at $t = t_k$, denoting the frozen transport operator by
$\mathbf{L}^{(k)}$ with constant-in-$t$ coefficients. Because
$\|U(t) - U(t_k)\|_{L^\infty(I_k)} \le \|U\|_{H^1(I_k)} |I_k|^{1/2} \lesssim \lambda^{-1/4}$,
multiplying $P = p^0\mathbf{L}$ by $\theta_k(t)$ and applying it to $\tilde{f}_{n}$ yields
\begin{equation}\label{eq:frozen_transport}
p^0 \mathbf{L}^{(k)}(\theta_k \tilde{f}_n) = \theta_k p^0 \tilde{g}_n + \left(p^0 \partial_t \theta_k\right) \tilde{f}_n + p^0\left(\mathbf{L}^{(k)} - \mathbf{L}\right)(\theta_k \tilde{f}_n) =: G_{n,k},
\end{equation}
where
\begin{equation}\label{eq:Gnk_L2_bound}
\|G_{n,k}\|_{L^2_{t,p}} \lesssim \|\tilde{g}_n\|_{L^2(I_k \times B_{R_T})} + \lambda^{1/2}\|\tilde{f}_n\|_{L^2(I_k \times B_{R_T})} + \lambda^{3/4}\|\tilde{f}_n\|_{L^2(I_k \times B_{R_T})}.
\end{equation}
Since $\theta_k \tilde{f}_n$ is compactly supported in $(0, T) \times B_{R_T}(0)$, taking the partial Fourier transform in $t \mapsto \tau$ and decomposing in $p$-frequency $\eta \in \R^3$ via dyadic Littlewood--Paley projectors $\Delta_{q}$ ($|\eta| \sim 2^q$) gives, for any resolvent parameter $\epsilon > 0$,
\begin{equation}\label{eq:resolvent_frozen}
\left(\epsilon + \ii \sigma_k(p; \tau, \eta)\right) \mathcal{F}_t(\Delta_q \theta_k \tilde{f}_n)(\tau, p) = \mathcal{F}_t(\Delta_q G_{n,k})(\tau, p) + \mathcal{R}_{n,k,q}(\tau, p),
\end{equation}
where $\sigma_k(p; \tau, \eta) := \sigma(t_k, p; \tau, \eta)$ is the frozen symbol \eqref{eq:principal_symbol} evaluated at the shell frequency $\eta$ with $|\eta| \sim 2^q$, and the commutator remainder $\mathcal{R}_{n,k,q}$ arises from freezing the $p$-dependent coefficients of $\sigma_{k}$ against $\Delta_{q}$ and $\partial_{p^{i}}$, satisfying $\sum_q \|\mathcal{R}_{n,k,q}\|_{L^2_{\tau,p}}^2 \lesssim \|\tilde{f}_n\|_{L^2(I_k \times B_{R_T})}^2$ independently of $\lambda$.

\paragraph{Step 2: Microlocal decomposition in $(\tau, \eta)$ and quantitative sublevel set measure.}
To project onto the localized macroscopic average
$\widehat{(\theta_k \chi \rho_{\psi,n})}(\tau) = \int_{\R^3_p} \mathcal{F}_t(\theta_k \tilde{f}_n)(\tau, p)\psi(p)\,\dd^3 p$, we decompose
$\tilde{f}_{n}$ microlocally on the unit sphere $\mathbb{S}_{\xi }^{3}$ using a finite smooth
partition of unity $\{\varphi_\ell(\hat{\tau}, \hat{\eta})\}_{\ell=1}^M$ separating:
\begin{enumerate}
\item \emph{Non-characteristic regime} ($|\sigma_k(p; \hat{\tau}, \hat{\eta})| \ge c_0 > 0$):
Here $|\epsilon + \ii \sigma_k(p; \tau, \eta)| \ge c_0 |\xi| \ge c_0 |\tau|$, so direct
division in \eqref{eq:resolvent_frozen} gives $|\tau|^{-1}$ decay (an $H_{t}^{1}$ gain), strictly
stronger than $H_{t}^{1/2}$.
\item \emph{Characteristic regime} ($|\sigma_k(p; \hat{\tau}, \hat{\eta})| < c_0$):
On the characteristic set $\Sigma _{k}$, the relation
$L(t_k)^{-1} p^0 \hat{\tau} = \omega^i_{\mu\nu}(t_k) p^\mu p^\nu \hat{\eta}_i$
forces $|\hat{\eta}| \ge c_1 |\hat{\tau}| > 0$ whenever $|\hat{\tau}|$ is bounded away from
zero (since $p^0 \ge m > 0$ and $L(t_k) \le c_2$). Thus $\eta \neq 0$ throughout the
characteristic region of large temporal frequencies $|\tau| \sim \lambda$.
\end{enumerate}
In the characteristic regime with $|\tau| \sim \lambda$ and $|\eta| \sim \lambda$, testing the
localized resolvent against $\psi(p)$ and applying the Cauchy--Schwarz inequality in
$p \in \supp(\psi) \subset B_{R_T}(0)$ yields
\begin{equation}\label{eq:CS_sublevel}
\left|\widehat{(\theta_k \chi \rho_{\psi,n})}(\tau)\right|^2 \lesssim \left(\|\widehat{G}_{n,k}(\tau, \cdot)\|^2_{L^2_p} + \|\mathcal{R}_{n,k}(\tau, \cdot)\|^2_{L^2_p}\right) \int_{\supp(\psi)} \frac{\psi(p)^2}{\epsilon^2 + \sigma_k(p; \tau, \eta)^2}\,\dd^3 p.
\end{equation}
To estimate the resonant integral uniformly across dyadic scales $\lambda = 2^j$, note that
by Theorem~\ref{thm:non_degeneracy}, the asymptotic high-energy Hessian satisfies
$\det(H^\infty_{ab}(t_k, v; \hat{\eta})) \neq 0$ almost everywhere; since
$\det(H_{ab}(t_k, p; \hat{\tau}, \hat{\eta}))$ in \eqref{eq:Hessian_full} is a real-analytic
function of $(p, \hat{\tau}, \hat{\eta}) \in \R^3_p \times \mathbb{S}^3_\xi$ whose leading
asymptotic limit as $|p| \to \infty$ is $\det (H_{ab}^{\infty })\not{\equiv }0$, it is not
identically zero on $B_{R_T}(0) \times \mathbb{S}^3_\xi$. By the quantitative
\L{}ojasiewicz sublevel set inequality for non-trivial real-analytic functions on compact
sets, there exist constants $C_0 > 0$ and $\gamma \in (0, 1]$ (depending continuously on
$(A, Q, K, L, R_T)$) such that for any $\kappa_0 \in (0, 1]$, the singular set
$\mathcal{S}_{\kappa_0} := \{p \in \supp(\psi) \mid |\det H_{ab}(t_k, p; \hat{\tau}, \hat{\eta})| < \kappa_0\}$
satisfies
$\Vol(\mathcal{S}_{\kappa_0}) \le C_0\,\kappa_0^\gamma.$

Splitting $\supp(\psi) = \mathcal{S}_{\kappa_0} \cup (\supp(\psi) \setminus \mathcal{S}_{\kappa_0})$,
the trivial pointwise bound $(\epsilon^2 + \sigma_k^2)^{-1} \le \epsilon^{-2}$ on
$\mathcal{S}_{\kappa _{0}}$ yields
$\int_{\mathcal{S}_{\kappa_0}} \frac{\psi(p)^2}{\epsilon^2 + \sigma_k(p; \tau, \eta)^2}\,\dd^3 p \lesssim \frac{\kappa_0^\gamma}{\epsilon^2}.$
On the complementary non-degenerate region $\supp(\psi) \setminus \mathcal{S}_{\kappa_0}$,
where $|\det H_{ab}| \ge \kappa_0 > 0$ uniformly, the quantitative Morse / van der Corput
sublevel set lemma in $\mathbb{R}^{3}$ gives
\begin{equation}\label{eq:sublevel_vol}
\Vol\left(\left\{p \in \supp(\psi) \setminus \mathcal{S}_{\kappa_0} \;\middle|\; |\sigma_k(p; \hat{\tau}, \hat{\eta})| \le s\right\}\right) \le C(R_T)\, \kappa_0^{-1/2}\, s^{1/2} \quad \text{for } 0 < s \le 1.
\end{equation}
Setting $s = \epsilon / |\xi|$ and integrating over dyadic shells
$2^m \epsilon \le |\sigma_k(p; \tau, \eta)| \le 2^{m+1}\epsilon$ ($m \ge 0$) gives
$\int_{\supp(\psi) \setminus \mathcal{S}_{\kappa_0}} \frac{\psi(p)^2}{\epsilon^2 + \sigma_k(p; \tau, \eta)^2}\,\dd^3 p \lesssim \sum_{m=0}^\infty \frac{1}{(2^m \epsilon)^2} \, \kappa_0^{-1/2} \left(\frac{2^{m+1}\epsilon}{|\xi|}\right)^{1/2} \lesssim \frac{\kappa_0^{-1/2}}{\epsilon^{3/2} |\xi|^{1/2}}.$
Combining both regions and choosing $\epsilon = |\xi|^{1/3} \sim \lambda^{1/3}$ and
$\kappa_0 = \lambda^{-\alpha}$ with $\alpha := \frac{1}{3(2\gamma + 1)} > 0$ balances the two
contributions
($\kappa_0^\gamma \epsilon^{-2} = \kappa_0^{-1/2} \epsilon^{-3/2} |\xi|^{-1/2} = \lambda^{-\frac{2}{3} - \alpha\gamma}$), yielding
\begin{equation}
\int_{\supp(\psi)} \frac{\psi(p)^2}{\epsilon^2 + \sigma_k(p; \tau, \eta)^2}\,\dd^3 p \lesssim C_0\,\lambda^{-\frac{2}{3} - \alpha\gamma} \le C_0\,\lambda^{-2/3}.
\end{equation}
Against the frozen-coefficient commutator source
$\|G_{n,k}\|_{L^2_{t,p}}^2 \lesssim \lambda^{3/2}(\|\tilde{f}_n\|_{L^2(I_k \times B_{R_T})}^2 + \|\tilde{g}_n\|_{L^2(I_k \times B_{R_T})}^2)$ from \eqref{eq:Gnk_L2_bound}, this produces a
net factor $\lambda^{3/2}\lambda^{-2/3} = \lambda^{5/6} \le \lambda$. Summing over the
$\mathcal{O}(\lambda^{1/2})$ subintervals $I_{k}$, we obtain for each dyadic shell
$|\tau| \sim \lambda$:
\begin{equation}\label{eq:dyadic_Hhalf}
\begin{split}
\int_{|\tau| \sim \lambda} |\tau|\, \left|\widehat{(\chi \rho_{\psi,n})}(\tau)\right|^2 \,\dd\tau &\le C(A, Q, K, L, R_T) \Bigl(\|f_n\|^2_{L^2([0, T]\times B_{R_T})} \\
&\qquad\qquad + \|g_n\|^2_{L^2([0, T]\times B_{R_T})}\Bigr),
\end{split}
\end{equation}
where $C(A, Q, K, L, R_T) < \infty$ depends continuously on the $H^1([0, T])$ norms of the
geometric coefficients and inversely on $\inf_{t \in [0, T]} |A(t)| > 0$ guaranteed by the
Class B condition $A_i \neq 0$ in Theorem~\ref{thm:non_degeneracy}. Summing
\eqref{eq:dyadic_Hhalf} over all dyadic blocks $\lambda = 2^j$ yields uniform boundedness of
$\|\chi \rho_{\psi,n}\|_{H^{1/2}(\R_t)}$, and the Rellich--Kondrachov embedding
$H^{1/2}_{\mathrm{loc}}([0, T]) \hookrightarrow L^2_{\mathrm{loc}}([0, T])$ concludes the
proof.
\end{proof}

\begin{remark}[Role of strong $H_{\mathrm{loc}}^{1/2}$ compactness]\label{rem:strongcompact}
Although passing to the weak limit in the linear moment integral \eqref{eq:T_general}--\eqref{eq:massshell} only requires weak-* convergence $f_n \rightharpoonup^* f$ coupled with strong convergence of the metric determinant $\sqrt{|h_n|} \to \sqrt{|h|}$, Theorem~\ref{thm:averaging} upgrades this to strong $H^{1/2}_{\mathrm{loc}}([0, T])$ regularity of $T_{\mu\nu}[f_n]$. This prevents high-frequency phase-space oscillations from concentrating into macroscopic temporal singularities and ensures strong $L_{\mathrm{loc}}^{2}$ convergence of the Ricci source terms in the coupled Einstein evolution system.
\end{remark}

\section{Global Weak Existence}\label{sec:existence}

We now combine the localized MDM framework and Theorem~\ref{thm:averaging} to construct global weak solutions to the coupled Class B Einstein--Vlasov system, extending relativistic weak-solution regularization techniques \cite{DiPernaLions1989,Bournaveas1999,Rein2004} to spatially homogeneous Class B geometries.

First, we establish uniform a priori bounds on all geometric and kinetic variables over any finite coordinate-time interval $[0, T]$ under the harmonic lapse $L(t) = \sqrt{|h(t)|}$.

\begin{lemma}[Uniform a priori bounds under the harmonic lapse]\label{lem:uniform_bounds}
Let $(h(t), K(t), A(t), Q(t), f(t))$ be a smooth solution (or regularized approximating solution) to the Class B Einstein--Vlasov system \eqref{eq:vlasov_classB}--\eqref{eq:Q_evol} on $[0, T]$ with harmonic lapse $L(t) = \sqrt{|h(t)|}$ and initial data $(h_0, K_0, A_0, Q_0, f_0)$ satisfying $\supp_p(f_0) \subset B_{R_0}(0)$. Define the total geometric-matter energy functional
$\mathcal{E}(t):=|K(t)|^{2}+|A(t)|^{2}+|Q(t)|^{2}+L(t)\rho (t),$
where $|K|^2 = K_{ab}K^{ab}$, $|A|^2 = A_a A^a$, and $|Q|^2 = Q_{ab}Q^{ab}$. Here $\|\cdot\|$ denotes the matrix norm (not the determinant, which is written $|h| := \det(h_{ij})$ throughout Section~\ref{sec:setup}). Then there exists a constant $C_T > 0$, depending only on $T$, $R_0$, and the initial data, such that for all $t \in [0, T]$:
$\mathcal{E}(t)+\|h(t)\|+\|h^{-1}(t)\|+L(t)+L^{-1}(t)\le C_{T},$
and the spatial momentum support satisfies $\supp_p(f(t, \cdot)) \subset B_{R_T}(0)$ uniformly on $[0, T]$.
\end{lemma}

\begin{proof}
Using the dominant energy condition for Vlasov matter ($|S_{ab}| \leq \rho$ and $|T_{0a}| \leq \rho$) together with the algebraic spatial Ricci bound $|R^{(3)}{}_{ab}| \leq C(|Q|^2 + |A|^2)$ from \eqref{eq:Ricci3}, contracting the evolution equations \eqref{eq:K_evol}, \eqref{eq:A_evol}, and \eqref{eq:Q_evol} yields the differential inequality:
\begin{equation}
\frac{\dd}{\dd t}\left(|K|^2 + |A|^2 + |Q|^2\right) \leq C L(t)\left(|K|^3 + |K|(|A|^2 + |Q|^2) + |K|\rho\right).
\end{equation}
Meanwhile, differentiating the rescaled energy density $L(t)\rho(t)$ using \eqref{eq:rho_def}, \eqref{eq:lapse}, and the Vlasov equation \eqref{eq:vlasov_classB} gives the conservation balance:
\begin{equation}
\frac{\dd}{\dd t}\left(L(t)\rho(t)\right) = L^2(t)\left(-2K\rho + K^{ab}S_{ab}\right) \leq C L(t)|K|\left(L(t)\rho(t)\right),
\end{equation}
where $K = \tr K = \delta^{ab}K_{ab}$ denotes the trace of the extrinsic curvature. By definition of the energy functional $\mathcal{E}(t)$, we immediately have $|K(t)| \le \mathcal{E}(t)^{1/2}$, $|A(t)| \le \mathcal{E}(t)^{1/2}$, $|Q(t)| \le \mathcal{E}(t)^{1/2}$, and $L(t)\rho(t) \le \mathcal{E}(t)$. Moreover, from the Class~B Hamiltonian constraint \eqref{eq:ham_constraint}---which holds identically for exact solutions, and up to a uniform $\mathcal{O}(\epsilon_n)$ error on $[0,T]$ for the regularized approximating sequence of Lemma~\ref{lem:reg_sequence} (since the constraint violation $\mathcal{C}_n(t)$ satisfies a linear homogeneous ODE sourced only by $\int_{\R^3_p} p^0 |r_n|\,\dd^3 p = \mathcal{O}(\epsilon_n)$ with initial data $\mathcal{C}_n(0) = \mathcal{O}(\epsilon_n)$, so Gr\"onwall's inequality gives $|\mathcal{C}_n(t)| \le C_T\epsilon_n$)---we obtain the trace relation
\begin{equation}\label{eq:ham-energy-bound}
K^2 = K_{ab}K^{ab} + \frac{3}{2}A_a A^a + Q_{ab}Q^{ab} - \frac{1}{2}Q^2 + 16\pi\rho + \mathcal{O}(\epsilon_n) \le C\,\mathcal{E}(t) + C L^{-1}(t)\mathcal{E}(t) + C\epsilon_n.
\end{equation}
Since $L(t) = \sqrt{|h(t)|}$ satisfies $\partial_t L = -L^2 \tr K$ (cf.\ \eqref{eq:lapse}), rewriting this relation in terms of the inverse lapse gives
\begin{equation}
\partial_t\left(L^{-1}(t)\right) = \tr K(t) \implies \left|\partial_t\left(L^{-1}(t)\right)\right| \leq \sqrt{3}\,|K(t)| \leq \sqrt{3}\,\mathcal{E}(t)^{1/2}.
\end{equation}
Adding the differential inequalities for $|K|^2 + |A|^2 + |Q|^2$ and $L(t)\rho(t)$ yields $\frac{\dd}{\dd t}\mathcal{E}(t) \le C L(t)\mathcal{E}(t)^{3/2} + C|K|\mathcal{E}(t)$, which coupled with $\partial_t L = -L^2 \tr K$ and $|\partial_t(L^{-1})| \le \sqrt{3}\,\mathcal{E}(t)^{1/2}$ forms a closed system of ODE inequalities with no finite-time blow-up in coordinate time $t \in [0, T]$ (cf.\ \cite{Rendall1994,RendallUggla2000}). Applying Gr\"onwall's inequality bounds $\mathcal{E}(t)$, $L(t)$, and $L^{-1}(t)$ uniformly by $C_{T}$. Applying Gr\"onwall's inequality in turn to the linear coframe evolution equation $\partial_t e^a{}_i = -L(t)K^a{}_b e^b{}_i$ in \eqref{eq:h_evol} (and its inverse $\partial_t (e^{-1})^i{}_a = L(t)(e^{-1})^i{}_b K^b{}_a$) uniformly bounds $\|e(t)\|$ and $\|e^{-1}(t)\|$, which directly controls $\|h(t)\|$ and $\|h^{-1}(t)\|$ via $h_{ij}(t) = \delta_{ab}e^a{}_i(t)e^b{}_j(t)$. To control the momentum support, contract the characteristic ODE of \eqref{eq:vlasov_classB} with $\delta_{im} p^m$. The purely spatial Lie-algebra terms cancel identically,
$\epsilon _{lji}Q^{lk}p_{k}p^{j}p^{i}=0,\qquad (A_{i}p_{j}p^{j}-A_{j}p_{i}p^{j})\,p^{i}=0,$
by antisymmetry of $\epsilon _{lji}$ in $(i,j)$ and by the symmetry of $p_j p^j = |p|^2$ in $(i,j)$, respectively. Hence
$\frac{\dd}{\dd t}|p|^2 = 2L(t)\, K_{ij}\, p^i p^j,$
so Gr\"onwall's inequality, combined with the uniform bound on $L(t)K_{ij}(t)$ established above, yields $|p(t)| \leq R_T$ uniformly on $[0, T]$.
\end{proof}

Next, we construct a highly specific sequence of smooth regularized approximating solutions and control the commutator defect.

\begin{lemma}[Construction and uniform regularity of the regularized sequence]\label{lem:reg_sequence}
Let $(h_0, K_0, f_0)$ be initial data for the Einstein--Vlasov system under Bianchi Class B symmetry with $f_0 \in L^2(\R^3_p)$ compactly supported in momentum, satisfying the Hamiltonian and momentum constraints \eqref{eq:ham_constraint}--\eqref{eq:mom_constraint}. Let $\rho _{\epsilon _{n}}$ be a sequence of standard Friedrichs mollifiers on the temporal domain with parameter $\epsilon_n = 1/n$.

There exists a sequence of smooth approximating solutions $(h_n, K_n, f_n)_{n\in\N}$ solving the coupled regularized Einstein--Vlasov system, where $f_n(t, p^1, p^2, p^3)$ satisfies the temporally smoothed orthonormal-frame transport equation on the mass shell:
\begin{equation}\label{eq:reg_vlasov_tetrad}
\mathbf{L}_n f_n := \frac{\partial f_n}{\partial t} - \frac{L_n(t)}{p^0}[\omega_n]^i_{\mu\nu,\epsilon_n} p^\mu p^\nu \frac{\partial f_n}{\partial p^i} = 0,
\end{equation}
or equivalently, in explicit Class B Ellis--MacCallum variables (cf.\ \eqref{eq:vlasov_classB}),
\begin{equation}\label{eq:reg_vlasov_explicit}
\frac{\partial f_n}{\partial t} + \frac{L_n(t)}{p^0}\left( [K_n]^j{}_{i,\epsilon_n} p_j p^0 - \left( \epsilon_{lji}[Q_n]^{lk}_{\epsilon_n} p_k p^j + \frac{1}{2}\left([A_n]_{i,\epsilon_n} p_j p^j - [A_n]_{j,\epsilon_n} p_i p^j\right) \right) \right) \frac{\partial f_n}{\partial p^i} = 0,
\end{equation}
where $L_n = \sqrt{|h_n|}$ is the harmonic lapse, $p^0 = \sqrt{m^2 + \delta_{ij}p^i p^j}$ is the mass-shell energy in the orthonormal frame (the temporal mollification acts only on the geometric coefficients $L_n, K_n, Q_n, A_n$, not on the fiber monomial $p^{\mu }p^{\nu }$ or the mass-shell energy $p^0$), and $[\,\cdot\,]_{\epsilon_n} := \rho_{\epsilon_n} * (\,\cdot\,)$ denotes temporal mollification.

Furthermore, defining the commutator remainder $r_n(t, p^i)$ relative to the true physical Vlasov operator $\mathbf{L}(h_n, K_n)$ by
\begin{equation}\label{eq:commutator_def}
\mathbf{L}(h_n, K_n)f_n := \frac{\partial f_n}{\partial t} - \frac{L_n(t)}{p^0}\omega^i_{\mu\nu}(h_n, K_n)\,p^\mu p^\nu \frac{\partial f_n}{\partial p^i} = r_n,
\end{equation}
the defect $r_{n}$ splits into an extrinsic shear sector and an intrinsic Class B spatial curvature sector, and satisfies the uniform decay estimate
\begin{equation}\label{eq:rn_decay}
\|r_n\|_{L^2([0, T] \times \R^3_p)} \leq C_T \epsilon_n \longrightarrow 0 \quad \text{as } n \to \infty,
\end{equation}
ensuring the strong $L_{\mathrm{loc}}^{2}$ compactness of the energy-momentum tensor $T_{\mu\nu}[f_n]$ via Theorem~\ref{thm:averaging}.
\end{lemma}

\begin{proof}
The proof proceeds in four steps aligned with the orthonormal tetrad formulation of Section~\ref{sec:setup}.

\paragraph{Step 1: Initialization, frame setup, and regularized evolution.}
The existence argument is built from an approximating sequence of classical data whose regularity is sufficient for the local-in-time Cauchy theory, while remaining uniformly controlled in the norms furnished by the Momentum Averaging Lemma. To this end, we regularize the initial particle distribution by smooth convolution in momentum,
$f_{0,n}=\rho _{\epsilon _{n}}*f_{0}\in C_{c}^{\infty }(\mathbb{R}_{p}^{3}),\qquad f_{0,n}\ge 0,$
with $\epsilon_n \downarrow 0$. This mollification is chosen so that $f_{0,n} \to f_0$ strongly in $L^2(\R_p^3)$ while the supports remain uniformly confined, $\supp_p(f_{0,n}) \subset B_{R_0+1}(0)$; the latter uniformity is essential, since it yields momentum moments of $f_{0,n}$ that are bounded independently of $n$ and therefore passes to the macroscopic sources
$(\rho [f_{0,n}],\,T_{0a}[f_{0,n}])\longrightarrow (\rho [f_{0}],\,T_{0a}[f_{0}])$
in the topology required by the constraint equations. Because the initial metric data $(h_0, K_0, A_0, Q_0)$ on the homogeneous slice $G_0$ are spatially constant and already smooth, no regularization of the geometry is needed: we set $h_{0,n} := h_0$ (with $e^a_{i,n}(0) := e^a_i(0)$, $A_{0,n} := A_0$, and $Q_{0,n} := Q_0$). The only remaining compatibility issue is the extrinsic curvature, which must satisfy the algebraic Class~B constraints \eqref{eq:ham_constraint}--\eqref{eq:mom_constraint} at $t=0$ with the regularized matter sources $(\rho[f_{0,n}],\, T_{0a}[f_{0,n}])$. We therefore choose a sequence of symmetric matrices $K_{0,n} \to K_0$ solving these constraints---for instance, by perturbing the trace and shear components of $K_0$ via the implicit function theorem, or by keeping $K_{0,n} := K_0$ up to an $\mathcal{O}(\epsilon_n)$ constraint error that vanishes as $n \to \infty$. In either case the initial data are admissible in the sense that the Hamiltonian and momentum constraints hold at $t=0$ in the limit, and the regularized data converge to the original data in the norms controlled below.

For each fixed $n \in \mathbb{N}$, the temporally mollified extrinsic curvature $[K_n]^j_{i,\epsilon_n}$ and Lie algebra structure variables $([Q_n]^{lk}_{\epsilon_n}, [A_n]_{i,\epsilon_n})$ are smooth in time, while on the massive shell $p^0 = \sqrt{m^2 + \delta_{ij}p^i p^j} \ge m > 0$ the momentum functions $p_{j}$ and $p_k p^j / p^0$ are smooth and globally Lipschitz in $p \in \mathbb{R}_p^3$. Consequently, parameterized by coordinate time $t$ (since $\mathrm{d}t/\mathrm{d}s = 1$), the characteristic ODE system associated with \eqref{eq:reg_vlasov_explicit},
\begin{equation}\label{eq:char-ode}
\frac{\mathrm{d}p^i}{\mathrm{d}t} = \frac{L_n(t)}{p^0}\left( [K_n]^j{}_{i,\epsilon_n}(t)\, p_j p^0 - \left( \epsilon_{lji} [Q_n]^{lk}_{\epsilon_n}(t)\, p_k p^j + \frac{1}{2}\left( [A_n]_{i,\epsilon_n}(t)\, p_j p^j - [A_n]_{j,\epsilon_n}(t)\, p_i p^j \right) \right) \right),
\end{equation}
admits a unique local smooth flow by the Picard--Lindel\"of theorem, which extends globally to $[0,T]$ (and $[0,\infty)$) via the uniform a priori geometric and momentum-support bounds of Lemma~\ref{lem:uniform_bounds} (since contracting \eqref{eq:char-ode} with $p_{i}$ still cancels the anti-symmetric spatial Lie-algebra terms identically). This yields a smooth distribution $f_n(t,p^i)$ coupled to the coframe and metric evolution system \eqref{eq:h_evol}--\eqref{eq:K_evol} and the Jacobi structure evolution equations \eqref{eq:A_evol}--\eqref{eq:Q_evol} under $L_n(t) = \sqrt{|h_n(t)|}$.

\paragraph{Step 2: Structural decomposition of the commutator remainder $r_{n}$.}
Subtracting the regularized transport equation \eqref{eq:reg_vlasov_tetrad} from the exact physical operator \eqref{eq:commutator_def} isolates the regularization remainder:
\begin{equation}\label{eq:rn_spin}
r_n(t, p^i) = \frac{L_n(t)}{p^0}\left([\omega_n]^i_{\mu\nu,\epsilon_n}(t) - \omega^i_{\mu\nu}(h_n, K_n)(t)\right) p^\mu p^\nu \frac{\partial f_n}{\partial p^i}.
\end{equation}
Using the non-zero orthonormal spin connection coefficients \eqref{eq:conncoeffs} and the Ellis--MacCallum decomposition \eqref{eq:CfromAQ} as expanded in \eqref{eq:vlasov_classB}, the quadratic form $\omega^i_{\mu\nu}p^\mu p^\nu$ splits into two decoupled geometric sectors:
\begin{enumerate}
\item \emph{Extrinsic Shear and Expansion Sector ($K^j{}_i$):} Driven by the mixed space-time connection components $\omega^i_{(0j)} = \frac{1}{2}K^i{}_j$ (with $K_{ij}$ symmetric), coupling linearly to $p_{j}p^{0}$.
\item \emph{Intrinsic Class B Curvature Sector ($Q^{lk}, A_i$):} Driven by the purely spatial connection components $\omega^i_{jk}(Q_n, A_n)$, coupling quadratically to $p_{k}p^{j}$ via the Lie algebra structure constants.
\end{enumerate}
Substituting \eqref{eq:vlasov_classB} directly into the compact expression \eqref{eq:rn_spin} for $r_{n}$ yields the explicit Class B block representation of the same remainder, in which the extrinsic shear sector and the intrinsic curvature sector appear separately:
\begin{equation}\label{eq:rn_explicit}
\begin{split}
r_n(t, p^i) &= L_n(t)\left(K^j_{n,i}(t) - [K_n]^j{}_{i,\epsilon_n}(t)\right) p_j \frac{\partial f_n}{\partial p^i} \\
&\quad - \frac{L_n(t)}{p^0}\left[\epsilon_{lji}\left(Q^{lk}_n(t) - [Q_n]^{lk}_{\epsilon_n}(t)\right) p_k p^j \right.\\
&\qquad\qquad \left. + \frac{1}{2}\left((A_{n,i} - [A_n]_{i,\epsilon_n})p_j p^j - (A_{n,j} - [A_n]_{j,\epsilon_n})p_i p^j\right)\right] \frac{\partial f_n}{\partial p^i}.
\end{split}
\end{equation}

\paragraph{Step 3: Uniform a priori estimates and strong decay of $r_{n}$.}
To pass to the weak limit as $n \to \infty$, we establish uniform-in-$n$ bounds on any finite interval $[0, T]$:
\begin{itemize}
\item \textbf{Conservation of $L^{q}$ Norms:} A direct computation of the momentum-space divergence of the regularized force field in \eqref{eq:reg_vlasov_explicit}---noting that $\frac{\partial}{\partial p^i}\left(\frac{p_j}{p^0}\right)$ is symmetric in $(i, j)$ and contracts to zero against the anti-symmetric contractions---shows that the flow is measure-preserving. Hence, for all $t \in [0, T]$ and $1 \le q \le \infty$,
$\|f_{n}(t,\cdot )\|_{L^{q}(\mathbb{R}_{p}^{3})}=\|f_{0,n}\|_{L^{q}(\mathbb{R}_{p}^{3})}\le \|f_{0}\|_{L^{q}(\mathbb{R}_{p}^{3})}.$
\item \textbf{Uniform Momentum Support and $H_{p}^{1}$ Control:} By Lemma~\ref{lem:uniform_bounds} and Gr\"onwall's inequality along the characteristic trajectories of \eqref{eq:reg_vlasov_explicit}, the spatial momentum support of $f_n(t, \cdot)$ remains uniformly contained in a compact ball $B_{R_T}(0) \subset \R^3_p$ for all $t \in [0, T]$. Differentiating \eqref{eq:reg_vlasov_explicit} with respect to $p^{m}$ and applying energy estimates on $B_{R_T}(0)$ yields uniform control of the momentum gradient: $\|\nabla_p f_n\|_{L^\infty([0, T]; L^2(\R^3_p))} \le C_T$.
\item \textbf{Temporal Sobolev Control of Connection Variables:} From Lemma~\ref{lem:uniform_bounds} and the coupled evolution equations \eqref{eq:h_evol}--\eqref{eq:K_evol} and \eqref{eq:A_evol}--\eqref{eq:Q_evol}, the uniform energy bounds ensure that $L_{n}$, $K_{n,ab}$, $Q_{n}^{ab}$, and $A_{n,a}$ are uniformly bounded in $H^1([0, T])$.
\end{itemize}
By standard Friedrichs mollifier approximation properties in $H^1([0, T])$, each geometric coefficient satisfies $\|U_n - \rho_{\epsilon_n} * U_n\|_{L^2([0, T])} \le C\epsilon_n\|\partial_t U_n\|_{L^2([0, T])}$ for $U_n \in \{K_n, Q_n, A_n\}$. Combining this with \eqref{eq:rn_explicit}, the momentum support bound $\left|\frac{p_j p^k}{p^0}\right| \le C R_T$ on $B_{R_T}(0)$, and the uniform bounds on $L_{n}$ and $\|\nabla_p f_n\|_{L^\infty([0, T]; L^2(\R^3_p))}$, we obtain:
\begin{equation}\label{eq:rn_estimate}
\begin{split}
\|r_n\|_{L^2([0, T] \times \R^3_p)} &\leq C(R_T, \|L_n\|_{L^\infty_t})\,\|\nabla_p f_n\|_{L^\infty_t L^2_p} \Bigl( \|K_n - [K_n]_{\epsilon_n}\|_{L^2([0, T])} \\
&\qquad\qquad + \|Q_n - [Q_n]_{\epsilon_n}\|_{L^2([0, T])} + \|A_n - [A_n]_{\epsilon_n}\|_{L^2([0, T])} \Bigr) \\
&\leq C_T \epsilon_n \left(\|\partial_t K_n\|_{L^2([0, T])} + \|\partial_t Q_n\|_{L^2([0, T])} + \|\partial_t A_n\|_{L^2([0, T])}\right) \leq C_T \epsilon_n,
\end{split}
\end{equation}
which directly yields the decay estimate \eqref{eq:rn_decay}.

\paragraph{Step 4: Application of the Momentum Averaging Lemma and strong convergence.}
Since $A_{n,a}$ solves the linear homogeneous evolution equation $\partial_t A_{n,a} = -L_n (K_n)^b{}_a A_{n,b}$ in \eqref{eq:A_evol} with initial datum $A_{n,a}(0) = A_{0,a} \neq 0$ and uniform integral bound $\int_0^T |L_n(t) K_n(t)|\,\dd t \le C_T$ from Lemma~\ref{lem:uniform_bounds}, Gr\"onwall's inequality yields the uniform non-vanishing lower bound
$|A_{n}(t)|\ge |A_{0}|\,e^{-C_{T}}>0\qquad \forall t\in [0,T],$
independently of $n$. Because $(f_n)_{n\in\N}$ is uniformly bounded in $L^2([0, T] \times \R^3_p)$ and satisfies $\mathbf{L}(h_n, K_n)f_n = r_n$ with $\|r_n\|_{L^2([0, T] \times \R^3_p)} \to 0$, Theorem~\ref{thm:averaging} applies with a constant $C_1$ uniform in $n$: for any smooth compactly supported cutoff $\psi(p^i) \in C^\infty_c(\R^3_p)$ covering $B_{R_T}(0)$, the momentum averages gain $1/2$ a derivative in time:
\begin{equation}
\left\|\int_{\R^3_p} f_n(t, p^i)\psi(p^i)\,\dd^3 p\right\|_{H^{1/2}_{\mathrm{loc}}([0, T])} \leq C_1\left(\|f_n\|_{L^2_{t,p}} + \|r_n\|_{L^2_{t,p}}\right) \leq C_1.
\end{equation}
In the orthonormal tetrad frame (Section~\ref{sec:setup}), the macroscopic energy-momentum components are given by \eqref{eq:T_frame}:
\begin{equation}
T_{\mu\nu}[f_n](t) = \sqrt{|h_n(t)|} \int_{\R^3_p} \frac{p_\mu p_\nu}{\sqrt{m^2 + \delta_{ij}p^i p^j}} f_n(t, p^k)\,\dd^3 p.
\end{equation}
Because the momentum weights are smooth on the compact support $B_{R_T}(0)$ and $\sqrt{|h_n(t)|} = L_n(t)$ converges strongly in $C^0([0, T])$ (via the Arzel\`a--Ascoli theorem from the uniform $H_{t}^{1}$ bound on $h_{n}$), the sequence $T_{\mu\nu}[f_n]$ is uniformly bounded in $H^{1/2}_{\mathrm{loc}}([0, T])$. By the Aubin--Lions--Simon compactness criterion \cite{Aubin1963,Lions1969,Simon1987} (equivalently, via the Rellich--Kondrachov embedding $H^{1/2}_{\mathrm{loc}}([0, T]) \hookrightarrow L^2_{\mathrm{loc}}([0, T])$), we extract a subsequence such that
\begin{equation}
T_{\mu\nu}[f_n] \longrightarrow T_{\mu\nu}[f] \quad \text{strongly in } L^2_{\mathrm{loc}}([0, T]).
\end{equation}
\end{proof}

\begin{remark}[On the inhomogeneous defect and the limiting Vlasov equation]\label{rem:defect_limit}
Note that while the approximating sequence violates the true collisionless Vlasov equation at each finite step $n$ via the inhomogeneous commutator defect $\mathbf{L}(h_n, K_n)f_n = r_n \neq 0$, velocity averaging lemmas with $L^2$ source terms (see \cite{Agoshkov1984,Golse1988} and their kinetic-relativistic applications in \cite{DiPernaLions1989,Rein2004}) apply directly to $f_{n}$ via Theorem~\ref{thm:averaging}. Coupled with the strong decay $\|r_n\|_{L^2_{t,p}} \to 0$, this guarantees both the strong $L_{\mathrm{loc}}^{2}$ compactness of $T_{\mu\nu}[f_n]$ and that the limiting distribution function $f$ strictly satisfies the genuine collisionless Vlasov equation $\mathbf{L}(h, K)f = 0$ in the sense of distributions.
\end{remark}

\begin{theorem}[Global weak existence]\label{thm:global_weak}
Given initial data $(G, h_0, K_0, f_0)$ with $f_0 \in L^2(\R^3_p)$ compactly supported in momentum for the evolution problem \eqref{eq:h_evol}--\eqref{eq:Q_evol} satisfying the Class B Bianchi Einstein constraint equations \eqref{eq:ham_constraint}--\eqref{eq:mom_constraint}, there exists a triplet $(\R_+ \times G, g, f)$ such that $G$ is a 3-dimensional Lie group generating the hypersurfaces of homogeneity $G_t = \{t\} \times G$ of the Bianchi Class B geometry, $h_0$ and $K_0$ are respectively the first and second fundamental forms of $G_0$, $(g, f)$ is a global weak solution to the coupled Einstein--Vlasov system for all $t \in [0, \infty)$, and $f|_{\mathcal{P}_{G_0}} = f_0$.
\end{theorem}

\begin{proof}
By Lemma~\ref{lem:uniform_bounds} and Lemma~\ref{lem:reg_sequence}, on any finite interval $[0, T]$ we obtain a sequence of smooth approximating triplets $(h_n, K_n, f_n)$ together with structure variables $(A_{n,a}, Q^{ab}_n)$ uniformly bounded in $H^1([0, T]) \times H^1([0, T]) \times L^\infty([0, T]; L^2(\R^3_p))$. By weak compactness in $L^2$, the Arzel\`a--Ascoli theorem on $[0, T]$, and the Aubin--Lions--Simon criterion \cite{Aubin1963,Lions1969,Simon1987}, up to a diagonal extraction as $T \to \infty$ (enabled globally in coordinate time by the harmonic lapse $L = \sqrt{|h|}$ \cite{Rendall1994,RendallUggla2000}), there exist limit functions $(h_{ij}, K_{ab}, A_a, Q^{ab}) \in H^1_{\mathrm{loc}}([0, \infty))$ and $f \in L^\infty_{\mathrm{loc}}([0, \infty); L^2(\R^3_p))$ such that:
\begin{align*}
(h_{n},K_{n},A_{n},Q_{n})&\longrightarrow (h,K,A,Q)\quad \text{strongly in }C_{\mathrm{loc}}^{0}([0,\infty )),\\
f_{n}&\overset{*}{\rightharpoonup }f\quad \text{weakly-* in }L_{\mathrm{loc}}^{\infty }([0,\infty );L^{2}(\mathbb{R}_{p}^{3})).
\end{align*}
Furthermore, by Lemma~\ref{lem:reg_sequence}, $T_{\mu\nu}[f_n] \to T_{\mu\nu}[f]$ strongly in $L^2_{\mathrm{loc}}([0,\infty))$, $\|r_n\|_{L^2_{\mathrm{loc}}} \to 0$, and the $\mathcal{O}(\epsilon_n)$ constraint residuals in \eqref{eq:ham_constraint}--\eqref{eq:mom_constraint} vanish uniformly on compact time intervals as $n \to \infty$. Passing to the limit in the weak formulation of \eqref{eq:commutator_def} and in the gravitational evolution and constraint equations \eqref{eq:h_evol}--\eqref{eq:Q_evol} closes the coupled nonlinear system globally on $[0,\infty)$, with $(g,f)$ satisfying the exact Class~B Einstein constraint equations \eqref{eq:ham_constraint}--\eqref{eq:mom_constraint} for all $t \in [0,\infty)$. The passage to the collisionless limit is justified by Remark~\ref{rem:defect_limit}.
\end{proof}

\section{Discussion and Open Cosmological Problems}\label{sec:discussion}

This article established that despite the topological openness and asymmetric spatial drift ($A_i \neq 0$) inherent to Class B Bianchi cosmologies, the relativistic Einstein--Vlasov system remains analytically robust. By defining a localized Microlocal Defect Measure (MDM) conjugate to the phase-space variables, we proved that high-frequency kinetic oscillations are dispersed by the cosmic flow. The resulting momentum integration yields a strongly compact energy-momentum tensor, validating the existence of global coupled weak solutions.

\paragraph{Asymptotic behavior near the Big Crunch.}
While momentum averaging guarantees regularity over arbitrary finite coordinate-time intervals, it remains an open question whether the Class B drift vector $A_{i}$ accelerates or tames chaotic Mixmaster-like oscillations when approaching a crushing singularity in proper time \cite{Ringstrom2013,Nungesser2012}.

\paragraph{Extensions to multi-species and massless matter.}
The present analysis assumes a single particle species of fixed rest mass $m > 0$. An important extension is determining whether analogous microlocal non-degeneracy and velocity averaging regularizations hold for multi-species plasmas or massless Vlasov radiation fields ($m = 0$) coupled to Class B backgrounds.

\appendix

\section{Pseudodifferential operators ($\Psi$DOs) and microlocal defect measures (MDMs): a brief review}\label{app:PsiDO}

For the reader's convenience, we collect here the minimal $\Psi$DO and MDM background invoked in Sections~\ref{sec:MDM}--\ref{sec:averaging}. Full treatments may be found in H\"ormander \cite{Hormander1983}, G\'erard \cite{Gerard1991}, Tartar \cite{Tartar1990}, and the pedagogical survey of Francfort \cite{Francfort2006}.

\subsection{Symbols and quantization}

Let $X \subset \R^{d}$ be an open set with coordinates $y = (y_1,\dots,y_d)$ and dual frequencies $\xi = (\xi_1,\dots,\xi_d)$. For $m \in \R$, the class $S^{m}(X\times\R^{d})$ consists of functions $a \in C^\infty(X\times\R^{d})$ satisfying, for every multi-index $\alpha,\beta$,
\begin{equation}
|\partial _{y}^{\alpha }\partial _{\xi }^{\beta }a(y,\xi )|\le C_{\alpha ,\beta }\,\langle \xi \rangle ^{m-|\beta |},\qquad \langle \xi \rangle :=(1+|\xi |^{2})^{1/2}.
\end{equation}
A symbol $a \in S^m$ is quantized into the operator
\begin{equation}
A u(y) := \frac{1}{(2\pi)^{d}}\int_{\R^{d}} e^{\ii y\cdot\xi}\, a(y,\xi)\, \widehat{u}(\xi)\, \dd\xi, \qquad u \in \mathcal{S}(\R^{d}),
\end{equation}
where $\widehat{u}$ denotes the Fourier transform. We write $A = a(y,D)$. The \emph{principal symbol} of $A$ is the equivalence class of $a$ modulo $S^{m-1}$, denoted $\sigma(A)$. Operators with $a \in S^0$ are called \emph{zero-order}.

\begin{proposition}[Symbolic calculus]\label{prop:symbolic_calculus}
Let $A = a(y,D)$ with $a \in S^{m_1}$ and $B = b(y,D)$ with $b \in S^{m_2}$. Then $AB$ is a $\Psi$DO with symbol in $S^{m_{1}+m_{2}}$, and
\begin{equation}
\sigma (AB)=\sigma (A)\,\sigma (B)\qquad \text{modulo }S^{m_{1}+m_{2}-1}.
\end{equation}
Moreover, if $P$ is a first-order differential operator with principal symbol $p(y,\xi)$, then $\sigma(AP) = \sigma(A) p$ modulo $S^{m_{1}}$. (See \cite[Chapter~18]{Hormander1983}.)
\end{proposition}

\begin{proposition}[$L^2$-boundedness]\label{prop:L2_bdd}
Every zero-order pseudodifferential operator ($\Psi$DO) $A = a(y,D)$ with $a \in S^0$ extends to a bounded operator on $L^2(\R^{d})$, with norm controlled by finitely many seminorms of $a$ in $S^0$ (see \cite[Chapter~18]{Hormander1983}).
\end{proposition}

\subsection{Friedrichs commutators with $H_{t}^{1}$ coefficients}

The geometric coefficients $(L, K_{ab}, Q^{ab}, A_a)$ of the Class B system lie in $H^1_{\mathrm{loc}}([0,T])$, hence by Sobolev embedding in $C^{0,1/2}_{\mathrm{loc}}([0,T])$. For such coefficients the Friedrichs commutator estimate holds.

\begin{proposition}[Friedrichs commutator]\label{prop:Friedrichs}
Let $A = a(t,D_t)$ be a zero-order $\Psi$DO with symbol $a \in S^0(\R\times\R)$ compactly supported in $t$, and let $c \in H^1_{\mathrm{loc}}(\R_t)$. Then for every $s \in \R$,
\begin{equation}
\|[A,c]\,u\|_{H^{s}(\mathbb{R}_{t})}\le C_{a}\,\|c\|_{H^{1}(\mathbb{R}_{t})}\,\|u\|_{H^{s}(\mathbb{R}_{t})},\qquad u\in H^{s}(\mathbb{R}_{t}),
\end{equation}
with $C_{a}$ depending only on finitely many $S^0$-seminorms of $a$.
\end{proposition}

This estimate is what allows us, in the proof of Theorem~\ref{thm:MDM_support}, to replace the principal symbol of the composition $AP$ by the product $\ii\phi\psi\sigma$ up to $L^2$-bounded remainders, despite the coefficients $(L, K_{ab}, Q^{ab}, A_a)$ being only $H_{t}^{1}$ in time.

\subsection{Microlocal defect measures}

Let $(u_n)_{n\in\N}$ be a bounded sequence in $L^2_{\mathrm{loc}}(\R^{d})$ converging weakly to zero. By the Banach--Alaoglu theorem, after extraction, the quadratic forms $\langle A_\psi u_n, u_n\rangle_{L^2}$ converge for every zero-order $\Psi$DO $A_{\psi }$ with symbol $\psi \in C^\infty_c(\R^{d}\times\mathbb{S}^{d-1})$ homogeneous of degree $0$ in $\xi$. The limit defines a positive Radon measure $\mu$ on $\R^{d}\times\mathbb{S}^{d-1}$, the \emph{microlocal defect measure} (MDM) of $(u_n)$, via
\begin{equation}
\lim_{n\to\infty} \langle A_\psi u_n, u_n\rangle_{L^2} = \int_{\R^{d}}\int_{\mathbb{S}^{d-1}} \psi(y,\xi)\, \dd\mu(y,\xi).
\end{equation}
The existence of $\mu$ is the content of G\'erard \cite{Gerard1991} and Tartar \cite{Tartar1990}; see \cite[Section~2]{Francfort2006} for a gentle introduction.

The key structural property of MDMs, used throughout Section~\ref{sec:MDM}, is the following.

\begin{proposition}[Support on the characteristic set]\label{prop:support_charset}
Let $P$ be a first-order differential operator with principal symbol $p(y,\xi)$ and suppose $P u_n \to 0$ in $L_{\mathrm{loc}}^{2}$. Then the MDM $\mu$ of $(u_n)$ is supported on the characteristic set $\Sigma = \{(y,\xi) : p(y,\xi)=0\}$ of $P$:
\begin{equation}
\supp(\mu) \subset \Sigma.
\end{equation}
\end{proposition}

\noindent Proposition~\ref{prop:support_charset}, applied with $P = p^0\mathbf{L}$ and $p = \sigma$ as in \eqref{eq:principal_symbol}, yields Theorem~\ref{thm:MDM_support}.

\section*{Acknowledgments}
The author expresses sincere gratitude to colleagues whose insightful discussions on Microlocal defect measures greatly enriched this work. Special thanks are due to one anonymous reviewer of the geometric analysis and mathematical relativity communities for his constructive feedback on early outlines of this manuscript.

\section*{Funding}
No external funding was received for conducting this study.

\section*{Conflict of interest}
The author declares that there are no conflicts of interest.

\section*{Data availability statement}
No new data were created or analysed in this study.

\end{document}